\documentclass[a4paper,12pt]{article}
\usepackage[top=3cm, bottom=3cm, left=3cm, right=3cm]{geometry} 
\usepackage{color}
\usepackage{rotating}
\usepackage{graphicx}
\usepackage{amsmath}
\usepackage{amssymb}
\usepackage{float}
\usepackage{subfig}
\usepackage{subfloat}
\usepackage{hyperref}
\def\displayandname#1{\rlap{$\displaystyle\csname #1\endcsname$}%
                      \qquad \texttt{\char92 #1}}

\begin{document}

\title{Dual Shear-Feedback Anisotropic Cosmology: A Bianchi-I Universe with Dynamically Anisotropic Matter and Dark Energy}

\author{R. Kanishka\thanks{email:
kanishka.rawat.phy@gmail.com}~ \\
\it $^*$Department of Physics, University Institute of Sciences, \\Chandigarh University, Mohali, Punjab, India 140413. \\
}
\maketitle

\begin{abstract}
The late-time accelerated expansion of the Universe is usually described by the spatially isotropic ($\Lambda$)CDM model. However, anisotropic cosmologies provide an alternative framework for investigating the possible influence of directional stresses on the evolution of the cosmic background. In this work, we propose a Dual Shear-Feedback Anisotropic Cosmology (DSFAC) model in an axisymmetric Bianchi-I spacetime, in which matter and dark energy develop independent shear-dependent anisotropic stresses governed by density-dependent response functions. These functions introduce cross-sector feedback, allowing the anisotropic response of each component to depend on the relative contributions of both matter and dark energy. Further incorporation of an interaction term (Q) has been done to describe energy exchange between these two components, with the resulting conservation equations accounting for both anisotropic feedback and inter-sector energy transfer. By introducing normalized density and shear variables, we construct a closed autonomous dynamical system and derive its critical points and corresponding Jacobian matrix to examine their local stability. Particular attention is given to the existence and physical admissibility of mixed dark-energy shear equilibrium solutions, including the conditions under which accelerated expansion can coexist with non-zero cosmic shear. The physical phase space is constrained by the cosmological density relation and the non-negativity of the normalized variables. The proposed framework provides a setting for exploring how independent shear responses and matter dark-energy energy exchange jointly influence cosmic anisotropy, the stability of cosmological solutions, and the late-time expansion history.
\end{abstract}

\newpage 
\section{Introduction}
\label{sec1}

The Lambda-CDM model \cite{citation1a} is a highly successful theory for the evolution of the Universe, incorporating cold dark matter and a cosmological constant, in a homogeneous and isotropic Friedmann-Lemaitre-Robertson-Walker (FLRW) Universe \cite{citation1b}. Despite its observational success, the physical origin of late-time accelerated expansion remains an important open question. This has encouraged investigations of alternative cosmological settings in which departures from exact isotropy can be examined while maintaining spatial homogeneity.

Bianchi cosmologies extend the FLRW framework by allowing different expansion rates alongwith different spatial directions \cite{citation2}. In particular, Bianchi type I provides a useful setting for studying anisotropic expansion because it retains spatial homogeneity while allowing nonzero shear. Its axisymmetric form, with two equivalent transverse directions and one distinct longitudinal direction, offers a relatively simple description of the relationship between directional expansion and the cosmic matter content.

The evolution of cosmological anisotropy depends strongly on the properties of the energy-momentum tensor. Wald demonstrated that, under suitable conditions, a positive cosmological constant drives a broad class of initially expanding homogeneous cosmologies towards de Sitter expansion \cite{citation3}. Related investigations have examined the suppression of anisotropy in inflationary scenarios \cite{citation4}. However, the presence of anisotropic stresses can modify this behaviour, making the evolution of shear dependent on the particular dark-energy and matter prescriptions adopted. Anisotropic dark-energy models have already been studied in Bianchi-I cosmology, including their background dynamics and perturbations \cite{citation5}. Observational constraints based on Type Ia supernovae have also been used to investigate possible departures from isotropic dark-energy expansion \cite{citation6}.

Motivated by these studies, we develop a framework termed Dual Shear-Feedback Anisotropic Cosmology (DSFAC). The model considers independent shear-dependent anisotropic stresses in the matter and dark-energy sectors. Each component is assigned its own feedback prescription, allowing their respective contributions to the evolution of cosmic shear to be examined separately. This approach makes it possible to investigate whether matter related and dark-energy related anisotropic responses reinforce or suppress the background shear. We also incorporate an interaction term \(Q\), representing energy transfer between dark energy and matter. This extension allows the combined effects of anisotropic feedback and dark-sector energy exchange to be studied within a common framework. The interaction modifies the individual energy-conservation equations while preserving the total energy balance.

To examine the resulting cosmological dynamics, we formulate the Einstein field equations and component-wise conservation laws in terms of normalized density and shear parameters. The Friedmann constraint reduces the system to an autonomous description involving the dark-energy density and normalized shear, with the matter density determined by the corresponding closure relation. We further determine the equilibrium conditions and construct the Jacobian matrix to investigate the local stability of the critical points. Physical solutions are identified by requiring non-negative density parameters and satisfaction of the cosmological constraint.

The main purpose of this work is to establish the dynamical structure of DSFAC and examine how independent shear feedback and energy exchange influence the evolution of anisotropy and cosmic expansion. The analysis provides the mathematical basis for identifying physically admissible equilibrium solutions and assessing their stability. The paper has been organized as follows: Section~\ref{sec2} explains a basic framework for the Bianchi-I geometry. In section~\ref{density} the density-dependent cross-feedback shear coupling has been discussed. Section~\ref{reduced} discusses reduced 2-dimensional dynamical system. In section~\ref{energy} an exchange of energy between matter and dark energy has been discussed. Last section~\ref{conclusions} end with the conclusions.

\section{Bianchi-I geometry with anisotropic matter and dark energy}\label{sec2}

We study a cosmological model that is homogeneous in space yet typically anisotropic, which follows a Bianchi-I spacetime and the contents of the Universe are made up of two parts: matter and dark energy. In contrast to the conventional perfect-fluid description, both components are permitted to possess anisotropic stresses in addition to their isotropic pressures. The purpose of this assumption is to provide a common framework in which the contributions of matter and dark energy to anisotropic cosmic expansion can be investigated \cite{citation7a}.

The Bianchi-I spacetime is a natural setting for this construction because it allows the expansion rates along different spatial directions to evolve independently while maintaining spatial homogeneity and zero spatial curvature. Anisotropic sources have previously been considered in cosmological studies of imperfect fluids and dark energy \cite{citation7}--\cite{citation8}. In particular, Koivisto and Mota examined the background evolution and perturbations of Bianchi-I cosmologies with anisotropic dark energy \cite{citation8}. The present formulation adopts the same general physical setting of direction-dependent stresses, while treating matter and dark energy as separate contributions to the total energy-momentum tensor.

We use a convention with \(c=1\) and take the metric sign choice to be \((-+++)\). In the comoving, orthonormal frame aligned with the main axes, we take the energy-momentum tensor to be diagonal, which implies that comoving observers measure no energy flow. We further assume that each component can be described by an isotropic energy density and isotropic pressure, together with a diagonal anisotropic stress whose spatial trace vanishes. These assumptions retain a clear distinction between the isotropic thermodynamic pressure and the directional stresses associated with anisotropy. The basic structure of the model consists of Bianchi-I geometry, anisotropic matter, anisotropic dark energy. The total energy-momentum tensor is assumed to arise from adding together the contributions from matter and from dark energy:

\begin{eqnarray}
T^\mu{}_\nu
=
T^\mu{}_{\nu(m)}
+
T^\mu{}_{\nu(DE)}
\label{eq:total_energy_momentum}
\end{eqnarray}

Here, \(T^\mu{}_{\nu(m)}\) denotes the energy-momentum tensor of matter, whereas \(T^\mu{}_{\nu(DE)}\) represents the dark-energy component. The additive decomposition assumes that these are the two components included in the model's cosmic medium; it does not, by itself, require an interaction between them or specify their individual conservation laws.

For the matter component, we introduce the energy density \(\rho_m\), the isotropic pressure \(p_m\), and the three principal anisotropic stress components \(\pi_i^m\), where \(i=1,2,3\) labels the spatial directions. Its energy-momentum tensor is written as

\begin{eqnarray}
T^\mu{}_{\nu(m)}
=
\mathrm{diag}
\left[
-\rho_m,\,
p_m+\pi_1^m,\,
p_m+\pi_2^m,\,
p_m+\pi_3^m
\right].
\label{eq:matter_tensor}
\end{eqnarray}

The negative sign in the temporal component follows from the adopted metric signature. The isotropic pressure \(p_m\) contributes equally to all three spatial diagonal components, whereas the quantities \(\pi_i^m\) describe the directional departures from that pressure. Consequently, the effective principal pressures of matter are \(p_m+\pi_1^m\), \(p_m+\pi_2^m\), and \(p_m+\pi_3^m\).

The dark-energy component is described in an analogous manner. Denoting its energy density and isotropic pressure by \(\rho_{DE}\) and \(p_{DE}\), respectively, and its principal anisotropic stresses by \(\pi_i^{DE}\), we write

\begin{eqnarray}
T^\mu{}_{\nu(DE)}
=
\mathrm{diag}
\left[
-\rho_{DE},\,
p_{DE}+\pi_1^{DE},\,
p_{DE}+\pi_2^{DE},\,
p_{DE}+\pi_3^{DE}
\right].
\label{eq:dark_energy_tensor}
\end{eqnarray}

This representation allows the matter and dark-energy sectors to have different isotropic equations of state and different anisotropic responses. In particular, the inclusion of \(\pi_i^{DE}\) permits the dark-energy pressure to depart from isotropy, an approach that has been investigated in earlier phenomenological models \cite{citation9}--\cite{citation10}. Similarly, the \(\pi_i^m\) terms allow the matter sector to depart from the perfect-fluid approximation. Their precise physical interpretation depends on the matter model and the constitutive prescription adopted for the anisotropic stress. The trace-free conditions have been imposed:

\begin{eqnarray}
\sum_{i=1}^{3}\pi_i^m=0,
\label{eq:matter_tracefree}
\end{eqnarray}

and

\begin{eqnarray}
\sum_{i=1}^{3}\pi_i^{DE}=0
\label{eq:de_tracefree}
\end{eqnarray}

These relations state that the anisotropic stresses do not contribute to the spatial trace of either component's energy-momentum tensor. For matter, for example, the sum of the three principal pressures is:

\begin{eqnarray}
\sum_{i=1}^{3}p_i^m
&=&
\sum_{i=1}^{3}\left(p_m+\pi_i^m\right)
\nonumber\\
&=&
3p_m+\sum_{i=1}^{3}\pi_i^m
\nonumber\\
&=&3p_m.
\label{eq:matter_pressure_trace}
\end{eqnarray}

Likewise, the total spatial pressure trace of the dark-energy component is:

\begin{eqnarray}
\sum_{i=1}^{3}p_i^{DE}
&=&
\sum_{i=1}^{3}\left(p_{DE}+\pi_i^{DE}\right)
\nonumber\\
&=&
3p_{DE}+\sum_{i=1}^{3}\pi_i^{DE}
\nonumber\\
&=&3p_{DE}.
\label{eq:de_pressure_trace}
\end{eqnarray}

Thus, the anisotropic stresses redistribute the pressure among the spatial directions without changing its spatial average. This trace-free decomposition is a standard way of separating isotropic pressure from anisotropic stress in relativistic fluid descriptions \cite{citation11}. It does not imply that the anisotropic stresses vanish individually; nonzero stresses are possible provided that their sum is zero.

The total spatial stress consequently contains both isotropic and anisotropic contributions from the two components. The trace-free conditions preserve the distinction between the mean pressure and its directional deviations, while allowing the anisotropic stresses to enter the directional gravitational field equations. This provides the basic energy-momentum structure required for studying a homogeneous anisotropic Universe sourced by matter and dark energy.

The Bianchi type-I cosmological model provides a useful geometrical framework for investigating the evolution of a spatially homogeneous but potentially anisotropic Universe. Unlike the standard Friedmann-Lemaitre-Robertson-Walker (FLRW) cosmological model, which assumes isotropy in all spatial directions, the Bianchi-I geometry allows the expansion rate to differ independently along three mutually orthogonal spatial axes. Consequently, this framework makes it possible to investigate the influence of anisotropic expansion on the dynamical evolution of the Universe and its approach towards an isotropic state.

The spacetime geometry of a Bianchi-I Universe can be described by a diagonal metric in which the spatial components are characterized by three independent, time-dependent scale factors. The corresponding line element is expressed as:

\begin{eqnarray}
ds^2=-dt^2+a_1^2(t)dx^2\
+a_2^2(t)dy^2+a_3^2(t)dz^2\
\label{eq1}
\end{eqnarray}

Here, (t) represents cosmic time, while (x), (y), and (z) are the comoving spatial coordinates. The functions ($a_{1}(t)$), ($a_{2}(t)$), and ($a_{3}(t)$) represent the directional scale factors associated with the three spatial directions. Their independent evolution permits different expansion histories along each axis, thereby incorporating the possibility of large-scale spatial anisotropy. In the limiting case where all three directional scale factors become identical, the metric reduces to the spatially flat FLRW geometry \cite{citation9}--\cite{citation10}.

To characterize the expansion dynamics in each spatial direction, three directional Hubble parameters are introduced. These quantities measure the fractional rate of change of the corresponding directional scale factors and are defined as:

\begin{eqnarray}
H_{i}=\frac{\dot{a_{i}}}{a_{i}}\
\qquad i=1,2,3.\
\label{eq2}
\end{eqnarray}

Here, the overdot has been denoted by the differentiation with respect to cosmic time. Thus, ($H_{1}$), ($H_{2}$), and ($H_{3}$) describe the expansion rates along (x), (y), and (z) directions, respectively. In an anisotropic cosmological setting, these parameters are not necessarily equal. Their differences provide a direct indication of the departure from isotropic expansion.

For describing the overall expansion of Universe, it is convenient to introduce an average Hubble parameter obtained from the arithmetic mean of the three directional expansion rates. Accordingly, the mean Hubble parameter is defined by:

\begin{eqnarray}
H=\frac13(H_{1}+H_{2}+H_{3})\
\label{eqn3}
\end{eqnarray}

This quantity represents average expansion rate of the spatial volume and provides a useful measure of the global cosmological evolution. In the isotropic limit, where $(H_{1}=H_{2}=H_{3})$, the mean Hubble parameter coincides with each individual directional Hubble parameter.

The average expansion can further be represented through a single effective scale factor, which incorporates the expansion of the entire spatial volume. This is particularly useful because it separates the overall volumetric evolution from the directional anisotropic effects. For this purpose, the mean scale factor is defined as geometric mean of the three directional scale factors:

\begin{eqnarray}
a = (a_{1} a_{2} a_{3})^{1/3}
\label{eqn4}
\end{eqnarray}

This definition implies that the physical volume of a comoving spatial element has been proportional to the cube of average scale factor, i.e., ($V\propto a^{3}$). Taking the logarithmic time derivative of eq.~\ref{eqn4}, one obtains:

\begin{eqnarray}
\frac{\dot{a}}{a}
=\frac{1}{3}\left(
\frac{\dot{a}_{1}}{a_{1}}
+\frac{\dot{a}_{2}}{a_{2}}
+\frac{\dot{a}_{3}}{a_{3}}
\right)
\label{eqn5}
\end{eqnarray}

Using the directional Hubble parameters defined in eq.~\ref{eq2}, the above expression can be written as:

\begin{eqnarray}
H=\frac{\dot{a}}{a}
=\frac{1}{3}(H_{1}+H_{2}+H_{3}).
\label{eqn6}
\end{eqnarray}

Therefore, the mean Hubble parameter is directly associated with temporal evolution of average scale factor and characterizes the expansion of total spatial volume. The distinction between the average and directional expansion rates is fundamental to anisotropic cosmology: the former describes the overall expansion, whereas the latter retain information about the directional differences in the geometry \cite{citation12}--\cite{citation13}.

\subsection{Decomposition of Anisotropic Expansion}
\label{decomposition}

In a Bianchi-I cosmological model, expansion of Universe can be separated into two distinct contributions: an isotropic component describing the average expansion and an anisotropic component accounting for deviations along the three spatial directions. This separation is useful for investigating the evolution of cosmic anisotropy independently of the overall expansion of the Universe. A convenient parametrization is obtained by expressing each directional scale factor in terms of mean scale factor and an additional time-dependent function representing the directional deviation.

Accordingly, the three directional scale factors are parametrized as:

\begin{eqnarray}\
a_{i}=a e^{\beta_{i}},\
\qquad i=1,2,3.\
\label{eqn7}
\end{eqnarray}

Here, (a) denotes average scale factor introduced in the previous section, whereas ($\beta_{i}(t)$) represents the anisotropic contribution associated with the (i)-th spatial direction. The functions ($\beta_{i}$) describe the departure of individual directional scale factors from the mean cosmological expansion. This parametrization provides a convenient way of separating the volume expansion from the distortion of the spatial geometry \cite{citation14}.

Since the average scale factor is defined through the geometric mean of the three directional scale factors, the anisotropic functions must satisfy a constraint. Substituting eq.~\ref{eqn7} into the definition $(a=(a_{1}a_{2}a_{3})^{1/3})$, we obtain

\begin{eqnarray}\
\beta_{1}+\beta_{2}+\beta_{3}=0\
\label{eqn8}
\end{eqnarray}

This condition ensures that the anisotropic contributions do not modify the average volume expansion. In other words, the functions ($\beta_{i}$) describe only the directional deformation of the spatial geometry, while the overall volumetric evolution remains governed by the mean scale factor (a(t)).

Taking the logarithmic time derivative of directional scale factors in eq.~\ref{eqn7}, the directional Hubble parameters can be expressed as:

\begin{eqnarray}\
H_{i}=H+\dot{\beta}_{i}\
\label{eqn9}
\end{eqnarray}

The above relation explicitly separates the directional expansion rate into its isotropic and anisotropic parts. The first term, (H), represents average expansion of the Universe, whereas second term, ($\dot{\beta}_{i}$), quantifies the additional expansion or contraction along the corresponding spatial direction.

To describe the anisotropic expansion more conveniently, we introduce the directional shear components as:

\begin{eqnarray}\
  \sigma_{i}=\dot{\beta}_{i}\
  \label{eqn10}
\end{eqnarray}

Differentiating the constraint in eq.~\ref{eqn8} with respect to cosmic time gives:

\begin{eqnarray}\
\sum_{i}\sigma_{i}=0\
\label{eqn11}
\end{eqnarray}

This condition indicates that the directional shear contributions collectively vanish. Therefore, the shear components describe deviations from the mean expansion without introducing an additional contribution to the average Hubble parameter. A nonzero value of any individual shear component indicates that the corresponding spatial direction evolves differently from the average cosmological expansion \cite{citation15}.

The overall magnitude of the anisotropic expansion can be characterized by a scalar quantity known as shear scalar. It is defined in terms of the directional shear components as:

\begin{eqnarray}\
\sigma^{2}=\frac{1}{2}\sum_{i}\sigma_i^{2}\
\label{eqn12}
\end{eqnarray}

The shear scalar provides a measure of the total deviation from isotropic expansion and is non-negative by construction. In the isotropic limit, all directional shear components vanish, resulting in $(\sigma^{2}=0)$. Conversely, a positive shear scalar indicates the presence of anisotropic expansion. Its evolution is particularly important for examining whether the Universe approaches isotropy as it expands or retains a non-negligible anisotropic contribution at late cosmological times \cite{citation16}.

Thus, this decomposition establishes a convenient mathematical framework in which the mean expansion and anisotropic dynamics can be treated separately. It will also be useful in constructing the subsequent gravitational field equations and investigating the dynamical evolution of anisotropic cosmological solutions.

\subsection{Matter Sector with Anisotropic Stress}
\label{mattersector}

In an anisotropic cosmology, the way matter is specified strongly affects how the geometry of spacetime changes over time. Under the standard cosmological picture, matter is usually modeled as a perfect fluid, defined by a uniform pressure in all directions together with an energy density. Yet within a Bianchi-I setting, one may also include stresses that vary with direction in order to study how they shape the anisotropic expansion. This broader approach yields a less restrictive account of the matter sector and makes it possible to analyze how matter and geometric anisotropy influence one another \cite{citation17}.

We consider the matter component to be described by an energy density ($\rho_{m}$) and an average pressure ($p_{m}$). For a barotropic matter fluid, the mean pressure is related to the energy density through the equation-of-state parameter ($w_{m}$), such that

\begin{eqnarray}\
p_{m}=w_{m}\rho_{m}\
\label{eqn133}
\end{eqnarray}

Here, ($w_{m}$) characterizes the thermodynamic nature of the matter component. In particular, its value determines the relationship between isotropic pressure and corresponding energy density. Although this relation is sufficient for describing a perfect fluid, it does not account for possible differences in pressure along distinct spatial directions.

To incorporate directional pressure variations, we extend the matter description by introducing an anisotropic stress contribution, denoted by ($\pi_i^{m}$). Accordingly, the effective pressure along the (i)-th spatial direction is expressed as:

\begin{eqnarray}\
p_{i}^{m}=w_{m}\rho_{m}+\pi_{i}^{m}\
\label{eqn13}
\end{eqnarray}

In this expression, the first term represents the isotropic pressure associated with the matter fluid, whereas the second term describes the directional deviation from the mean pressure. Thus, ($\pi_i^{m}$) provides a measure of the anisotropic stress acting along the corresponding spatial direction. The introduction of such a contribution allows the matter distribution to respond differently along different axes without changing its average pressure. This type of generalization is commonly employed in studies of anisotropic fluid cosmologies \cite{citation18}.

Since ($\pi_i^{m}$) represents deviations from the average matter pressure, its directional contributions must satisfy the traceless condition

\begin{eqnarray}\
\sum_{i}\pi_i^{m}=0\
\label{eqn14}
\end{eqnarray}

This restriction ensures that the anisotropic stresses do not introduce an additional contribution to the mean isotropic pressure. Consequently, the average of the three directional pressures remains equal to ($p_{m}=w_{m}\rho_{m}$). The anisotropic matter contribution therefore modifies the directional dynamics while preserving the prescribed mean equation of state.

The framework is not restricted to a particular type of matter fluid. For ordinary non-relativistic matter (dust), equation-of-state parameter takes the value $w_{m}=0$ indicating that the isotropic pressure vanishes, although anisotropic stresses may still be considered if the physical matter model supports them. For a radiation-dominated component, the corresponding parameter is $w_{m}=\frac{1}{3}$.

More generally, other barotropic matter components can be incorporated by allowing ($w_{m}$) to take an appropriate constant or time-dependent value.

Therefore, the matter sector constructed here provides a generalized description in which the isotropic thermodynamic properties and directional stress contributions are treated separately. This distinction is particularly relevant when examining the influence of matter anisotropy on the shear evolution and the dynamical behaviour of the Bianchi-I cosmological background.

\subsection{Dark-Energy Sector with Directional Pressure Anisotropy}
\label{darksector}

Dark energy is introduced as the component responsible for accelerated expansion of Universe at late cosmological times. In the standard cosmological framework, it is commonly represented by a perfect fluid whose pressure is related to its energy density through an equation-of-state parameter. However, when considering an anisotropic cosmological background, the possibility of direction-dependent dark-energy pressures provides a more general description of its dynamical behaviour. Such an extension allows us to investigate whether dark energy contributes only to the average cosmic expansion or also influences the evolution of anisotropy along different spatial directions.

We describe the dark-energy component by its energy density ($\rho_{DE}$) and mean isotropic pressure ($p_{DE}$). The corresponding barotropic equation of state is defined as

\begin{eqnarray}\
p_{DE}=w_{DE} \rho_{DE}\
\label{eqn15}
\end{eqnarray}

Here, ($w_{DE}$) denotes the mean dark-energy equation-of-state parameter. Its value determines the effective pressure associated with the dark-energy fluid and provides a means of distinguishing between different possible cosmological behaviours. For instance, ($w_{DE}=-1$) corresponds to a cosmological-constant-like component, whereas values different from (-1) describe dynamical dark-energy scenarios \cite{citation19}--\cite{citation20}.

To extend this description to an anisotropic spacetime, we allow the dark-energy pressure to vary along the three spatial directions. This directional dependence is incorporated through an additional anisotropic stress contribution, ($\pi_i^{DE}$). Consequently, the effective pressure associated with the (i)-th spatial direction takes the form

\begin{eqnarray}\
p_{i}^{DE}\
=
w_{DE} \rho_{DE}\
+
\pi_i^{DE}\
\label{eqn16}
\end{eqnarray}

In this expression, the first term represents the isotropic contribution determined by the mean dark-energy equation of state, while the second term accounts for deviation of the directional pressure from its average value. The inclusion of ($\pi_i^{DE}$) makes it possible to investigate the influence of dark-energy pressure anisotropy on the directional expansion rates and the associated shear dynamics. Similar considerations involving direction-dependent dark-energy equations of state have been explored in anisotropic cosmological investigations.

Since the anisotropic stress represents deviations from the mean dark-energy pressure, we impose the traceless condition:

\begin{eqnarray}\
\sum_{i}\pi_i^{DE}=0\
\label{eqn17}
\end{eqnarray}

This restriction guarantees that the sum of the directional anisotropic contributions vanishes, thereby preserving the prescribed mean pressure ($p_{DE}=w_{DE}\rho_{DE}$). Hence, the anisotropic stress modifies the directional pressure distribution without changing the average equation-of-state relation.

For a more direct physical interpretation, the directional equation-of-state parameters can be introduced by expressing each directional pressure in terms of the dark-energy density. Defining ($w_{i}^{DE}=p_{i}^{DE}/\rho_{DE}$), we obtain

\begin{eqnarray}\
w_{i}^{DE}\
=
w_{DE}\
+\
\frac{\pi_{i}^{DE}}{\rho_{DE}}\
\label{eqn18}
\end{eqnarray}

The above expression establishes a direct connection between the mean dark-energy equation of state and its directional counterparts. In particular, the deviation of ($w_i^{DE}$) from ($w_{DE}$) is determined by the relative magnitude of the anisotropic stress compared with the dark-energy density. Thus, even when the mean dark-energy equation of state remains fixed, effective pressure experienced along individual spatial directions may differ.

In the isotropic limit, where all anisotropic stress components vanish, the directional equation-of-state parameters become identical:

$w_{1}^{DE}=w_{2}^{DE}=w_{3}^{DE}=w_{DE}$

On the other hand, non-vanishing anisotropic stresses lead to direction-dependent effective equations of state, providing a possible mechanism through which dark energy can influence the anisotropic expansion of the Universe. This generalized description is particularly useful for investigating the relationship between dark-energy dynamics, cosmic shear, and the possible persistence or suppression of large-scale anisotropy.

Therefore, the proposed dark-energy sector retains the conventional barotropic description at the level of average pressure while allowing additional directional degrees of freedom. This formulation provides the basis for examining the coupled evolution of dark energy and anisotropic geometry within the Bianchi-I cosmological framework.

\section{Density-Dependent Cross-Feedback Shear Coupling}
\label{density}

To investigate the mutual influence of matter, dark energy, and anisotropic expansion, we introduce a generalized constitutive prescription in which the anisotropic stresses of both components are proportional to the directional shear. Unlike conventional models with fixed shear-response coefficients, the present framework allows the coupling strengths to evolve with the cosmological density parameters. This introduces a dynamical feedback mechanism between the matter and dark-energy sectors.

The anisotropic stress of matter is defined as:

\begin{eqnarray}
\pi_i^m
=
\rho_m\Lambda_m\frac{\sigma_i}{H}
\label{eqn19}
\end{eqnarray}
Similarly, the dark-energy anisotropic stress is prescribed by

\begin{eqnarray}
\pi_i^{DE}
=
\rho_{DE}\Lambda_{DE}\frac{\sigma_i}{H}
\label{eqn20}
\end{eqnarray}
Here, \(\Lambda_m\) and \(\Lambda_{DE}\) represent the effective shear-response functions of matter and dark energy, respectively. Their dependence on the evolving cosmological parameters is introduced through

\begin{eqnarray}
\Lambda_m
=
\alpha_0+\alpha_m\Omega_m
+\alpha_{DE}\Omega_{DE}
+\alpha_\sigma\Omega_\sigma
\label{eqn21a}
\end{eqnarray}

\begin{eqnarray}
\Lambda_{DE}
=
\beta_0+\beta_m\Omega_m
+\beta_{DE}\Omega_{DE}
+\beta_\sigma\Omega_\sigma
\label{eqn21b}
\end{eqnarray}

The coefficients \(\alpha_0,\alpha_m,\alpha_{DE},\alpha_\sigma\) and \(\beta_0,\beta_m,\beta_{DE},\beta_\sigma\) control the strength of the respective shear responses. The inclusion of cross-sector terms, particularly \(\alpha_{DE}\Omega_{DE}\) and \(\beta_m\Omega_m\), enables the anisotropic stress of one component to respond to the abundance of the other. Consequently, the shear dynamics become coupled to the evolving composition of the Universe, providing a phenomenological extension of anisotropic cosmological models \cite{citation21}--\cite{citation22}.

The central feature of this prescription is that matter and dark energy possess independent, dynamically varying shear-response functions, allowing their mutual feedback to influence the evolution of cosmic anisotropy.

The proposed framework describes an interconnected anisotropic cosmological system in which matter, dark energy, and cosmic shear jointly influence the evolution of directional stresses. The matter density and dark-energy density contribute independently to their respective anisotropic stress sectors, while the cosmic shear determines how these stresses respond to the directional expansion of the Universe. Consequently, the anisotropic behaviour of each component is governed not only by its own cosmological properties but also by the evolving geometry of spacetime.

An important feature of this construction is the presence of cross-sector feedback. The dark-energy density can influence the anisotropic stress of matter through its contribution to the matter shear-response function. Similarly, the matter density can modify the anisotropic stress of dark energy through the corresponding matter-dependent contribution to its shear-response function. Thus, the two components are dynamically connected even though their energy densities and mean equations of state remain separately defined.

This mechanism establishes a coupled relationship between the matter distribution, dark-energy evolution, and cosmic anisotropy. Unlike a description involving independent anisotropic fluids, the present prescription allows changes in one cosmological sector to modify the directional stress response of the other. Such coupling provides a framework for examining whether the combined feedback mechanisms enhance, suppress, or regulate the anisotropic expansion during different cosmological epochs \cite{citation22}--\cite{citation23}.

The resulting model therefore offers an extended perspective on anisotropic cosmological evolution, in which the isotropization of the Universe is determined not merely by the expansion history but also by the competing and mutually dependent shear responses of matter and dark energy.

\subsection{Einstein Field Equations and Cosmological Density Parameters}
\label{einstein}

To determine the background evolution of proposed anisotropic cosmological model, we employ the Einstein field equations with the gravitational coupling normalized to unity, such that

\begin{eqnarray}
  8\pi G=1
  \label{eqn22}
\end{eqnarray}

For the Bianchi-I geometry, the temporal component of the Einstein field equations relates the mean expansion rate to energy densities of matter and dark energy, together with the contribution arising from cosmic shear. The resulting generalized Friedmann constraint is:

\begin{eqnarray}
3H^2
=
\rho_m+\rho_{DE}+\sigma^2
\label{eqn23}
\end{eqnarray}

Here, the shear scalar accounts for the contribution of anisotropic expansion to the total cosmological energy budget \cite{citation24}.

For convenience, we introduce dimensionless density parameters corresponding to matter, dark energy, and cosmic shear. These are defined respectively as:

\begin{eqnarray}
\Omega_m=\frac{\rho_m}{3H^2}
\label{eqn24}
\end{eqnarray}

\begin{eqnarray}
\Omega_{DE}=\frac{\rho_{DE}}{3H^2}
\label{eqn25}
\end{eqnarray}

\begin{eqnarray}
\Omega_\sigma=\frac{\sigma^2}{3H^2}
\label{eqn26}
\end{eqnarray}

Substituting these definitions into the generalized Friedmann equation yields the fundamental cosmological constraint:

\begin{eqnarray}
\Omega_m+\Omega_{DE}+\Omega_\sigma=1
\label{eqn27}
\end{eqnarray}

This relation expresses the closure condition of the Bianchi-I cosmological model, indicating that the normalized contributions from matter, dark energy, and anisotropic expansion collectively account for the total cosmological budget. In the isotropic limit, \(\Omega_\sigma=0\), and the usual flat-Universe relation between matter and dark-energy density parameters is recovered. This constraint will serve as an important relation for formulating the autonomous dynamical system and investigating the stability of the proposed cosmological solutions \cite{citation25}.

\subsection{Effective Anisotropic Stress and Combined Feedback}
\label{effective}

The anisotropic stresses associated with matter and dark energy jointly determine the total directional stress acting on the Bianchi-I geometry. Since both components respond to the cosmic shear through their respective constitutive functions, their individual contributions can be combined to obtain the net anisotropic stress. This provides a convenient description of the collective influence of the two cosmological sectors on the evolution of anisotropy.

The total anisotropic stress is defined as:
\begin{eqnarray}
\pi_i^{tot}
=
\pi_i^m+\pi_i^{DE}
\label{eqn28}
\end{eqnarray}

Using the constitutive relations given in eqs.~\ref{eqn19} and ~\ref{eqn20}, we obtain:

\begin{eqnarray}
\pi_i^{tot}
=
\left(
\rho_m\Lambda_m+
\rho_{DE}\Lambda_{DE}
\right)
\frac{\sigma_i}{H}
\label{eqn28}
\end{eqnarray}

Substituting the normalized density parameters defined in eqs.~\ref{eqn24} and ~\ref{eqn25}, the combined anisotropic stress can be expressed in terms of the cosmological density fractions as:

\begin{eqnarray}
\pi_i^{tot}
=
3H
\left(
\Lambda_m\Omega_m+
\Lambda_{DE}\Omega_{DE}
\right)\sigma_i
\label{eqn29}
\end{eqnarray}

For non-vanishing \(\sigma_i\), this relation gives:

\begin{eqnarray}
\frac{\pi_i^{tot}}{\sigma_i}
=
3H
\left(
\Lambda_m\Omega_m+
\Lambda_{DE}\Omega_{DE}
\right)
\label{eqn30}
\end{eqnarray}
To simplify the subsequent cosmological equations, we introduce an effective anisotropic feedback parameter defined by:
\begin{eqnarray}
\Lambda_{\rm eff}
=
\Lambda_m\Omega_m+
\Lambda_{DE}\Omega_{DE}
\label{eqn31}
\end{eqnarray}

This effective quantity combines the individual shear responses according to the relative contributions of matter and dark energy. Consequently, it provides a compact measure of their collective influence on the anisotropic expansion. Its evolution reflects the density-dependent cross-feedback introduced in the proposed constitutive prescription and will play an important role in determining the conditions for isotropization and cosmological stability \cite{citation26}.

The evolution of anisotropy in the proposed Bianchi-I cosmological model is governed by trace-free spatial components of the Einstein field equations. These equations describe how the directional shear evolves under the combined influence of cosmic expansion and the anisotropic stresses generated by matter and dark energy. In the presence of total anisotropic stress, the shear evolution equation takes the form:

\begin{eqnarray}
\dot{\sigma}_i+3H\sigma_i
=
\pi_i^{tot}
\label{eqn32}
\end{eqnarray}

Substituting the effective anisotropic stress relation from eq.~\ref{eqn30}, we obtain:

\begin{eqnarray}
\dot{\sigma}_i+3H\sigma_i
=
3H\Lambda_{\rm eff}\sigma_i
\label{eqn33}
\end{eqnarray}

Rearranging the above expression gives the modified shear evolution equation:

\begin{eqnarray}
\dot{\sigma}_i
=
3H\left(\Lambda_{\rm eff}-1\right)\sigma_i
\label{eqn34}
\end{eqnarray}

The above equation establishes a direct connection between the evolution of directional anisotropy and the effective feedback generated by dark energy and matter. In particular, the sign and magnitude of \(\Lambda_{\rm eff}-1\) determine whether the shear grows, remains constant, or decreases during cosmic expansion. Therefore, the density-dependent feedback mechanism provides a means of investigating the conditions under which the Universe approaches isotropy or retains a non-vanishing anisotropic contribution.

\subsection{Matter Conservation with Anisotropic Stress}
\label{matter}

In an anisotropic spacetime, the matter density evolves under both the usual expansion dilution and the additional work associated with anisotropic stress. This follows from the covariant conservation law.

Assuming separate conservation of matter,
\begin{eqnarray}
\nabla_\mu T^{\mu\nu}_{(m)}=0,
\label{eqn35a}
\end{eqnarray}

the corresponding continuity equation is
\begin{eqnarray}
\dot\rho_m+
3H(\rho_m+p_m)
+\sigma_{ij}\pi_m^{ij}=0
\label{eqn35}
\end{eqnarray}
For a barotropic matter fluid, \(p_m=w_m\rho_m\), this becomes

\begin{eqnarray}
\dot\rho_m+
3H(1+w_m)\rho_m
+\sigma_{ij}\pi_m^{ij}=0
\label{eqn36}
\end{eqnarray}
Using the proposed matter shear-response relation,

\begin{eqnarray}
\pi^m_{ij}
=
\rho_m\Lambda_m\frac{\sigma_{ij}}{H},
\label{eqn37}
\end{eqnarray}
and the convention \(\sigma_{ij}\sigma^{ij}=2\sigma^2\), we obtain
\begin{eqnarray}
\sigma_{ij}\pi_m^{ij}
=
2\rho_m\Lambda_m\frac{\sigma^2}{H}
\label{eqn38}
\end{eqnarray}
Consequently, the matter conservation equation becomes:

\begin{eqnarray}
\dot\rho_m+
3H(1+w_m)\rho_m+
2\rho_m\Lambda_m\frac{\sigma^2}{H}=0
\label{eqn39}
\end{eqnarray}
Finally, introducing \(\sigma^2=3H^2\Omega_\sigma\), the evolution of matter density can be expressed as:

\begin{eqnarray} 
\dot\rho_m+
3H\left[
1+w_m+2\Lambda_m\Omega_\sigma
\right]\rho_m=0
\label{eqn40}
\end{eqnarray}

Eq.~\ref{eqn40} shows that the matter-density evolution is modified by combined influence of cosmic expansion and anisotropic shear feedback. In the isotropic limit, \(\Omega_\sigma=0\), the standard matter continuity equation is recovered.

\subsection{Dark-Energy Conservation under Anisotropic Expansion}
\label{dark}

Under the assumption that dark energy is separately conserved, its density evolution is governed by covariant conservation equation. In an anisotropic background, the shear couples to dark-energy anisotropic stress and contributes an additional term to its continuity equation \cite{citation22}.

The dark-energy conservation equation is
\begin{eqnarray}
\dot\rho_{DE}
+3H(1+w_{DE})\rho_{DE}
+\sigma_{ij}\pi_{DE}^{ij}=0
\label{eqn41}
\end{eqnarray}
Using the proposed dark-energy shear-response relation,

\begin{eqnarray}
\pi^{DE}_{ij}
=
\rho_{DE}\Lambda_{DE}
\frac{\sigma_{ij}}{H},
\label{eqn42}
\end{eqnarray}
together with \(\sigma_{ij}\sigma^{ij}=2\sigma^2\) and \(\sigma^2=3H^2\Omega_\sigma\), we obtain

\begin{eqnarray}
\dot\rho_{DE}
+3H
\left[
1+w_{DE}
+2\Lambda_{DE}\Omega_\sigma
\right]
\rho_{DE}=0
\label{eqn43}
\end{eqnarray}

Eq.~\ref{eqn43} demonstrates that dark-energy dilution is governed by its equation-of-state parameter as well as its shear-response function. Thus, both matter and dark energy experience anisotropic corrections to their density evolution, with the strength of each correction determined by its respective coupling function.

The anisotropic stress terms in the separate conservation equations can be incorporated into effective equation-of-state parameters. These parameters describe how the shear modifies the background density evolution of matter and dark energy. Such an interpretation is consistent with the treatment of anisotropic fluids in relativistic cosmology \cite{citation22}.

For matter, the effective equation-of-state parameter is:

\begin{eqnarray}
w_m^{eff}=w_m+2\Lambda_m\Omega_\sigma.
\label{eqn44}
\end{eqnarray}

Similarly, for dark energy,

\begin{eqnarray}
w_{DE}^{eff}=w_{DE}+2\Lambda_{DE}\Omega_\sigma.
\label{eqn45}
\end{eqnarray}

These expressions show that the same cosmic shear contributes to the effective evolution of both sectors, with the magnitude of the correction determined by their respective response functions. For matter, \(w_m=0\), and a cosmological-constant-like dark-energy component, \(w_{DE}=-1\), the expressions reduce to

\begin{eqnarray}
w_m^{eff}=2\Lambda_m\Omega_\sigma,
\label{eqn46}
\end{eqnarray}
and

\begin{eqnarray}
w_{DE}^{eff}=-1+2\Lambda_{DE}\Omega_\sigma
\label{eqn47}
\end{eqnarray}

Hence, nonzero shear can make the effective matter component depart from ideal dust behaviour and shift dark energy away from its cosmological-constant value at the background level.

The Raychaudhuri equation describes the evolution of the average expansion rate in a Bianchi-I Universe. In the present model, it is determined by the isotropic pressure and energy densities of dark energy and matter, together with the contribution from cosmic shear \cite{citation27}.

The averaged Einstein equation is:

\begin{eqnarray}
\dot H
=
-\frac12
\left[
\rho_m+p_m+
\rho_{DE}+p_{DE}
\right]
-\sigma^2
\label{eqn48}
\end{eqnarray}

Substituting the barotropic relations \(p_m=w_m\rho_m\) and \(p_{DE}=w_{DE}\rho_{DE}\), we obtain:

\begin{eqnarray}
\dot H
=
-\frac12
\left[
(1+w_m)\rho_m+
(1+w_{DE})\rho_{DE}
\right]
-\sigma^2
\label{eqn49}
\end{eqnarray}

Since the anisotropic stresses are trace-free,

\begin{eqnarray}
\sum_i\pi_i^m=0,
\qquad
\sum_i\pi_i^{DE}=0,
\label{eqn50}
\end{eqnarray}

They do not contribute directly to the mean pressure in eq.~\ref{eqn49}. Nevertheless, they influence the expansion indirectly through the evolution of the component densities and the shear. Thus, the average expansion remains coupled to the anisotropic dynamics of both cosmic fluids.

The deceleration parameter indicates if the average expansion of Universe is speeding up or slowing down \cite{citation27a}--\cite{citation27c}. One expresses it through the mean Hubble rate as follows:

\begin{eqnarray}
  q=-1-\frac{\dot H}{H^2}
  \label{eqn51}
\end{eqnarray}

Substituting the Raychaudhuri eq.~\ref{eqn49} and using the density parameters, we obtain:

\begin{eqnarray}
q=
-1+
\frac32(1+w_m)\Omega_m
+\frac32(1+w_{DE})\Omega_{DE}
+3\Omega_\sigma
  \label{eqn52}
\end{eqnarray}

For matter, \(w_{m}=0\), and cosmological-constant-like dark energy, \(w_{DE}=-1\), this expression simplifies to

\begin{eqnarray}
q=
\frac12-\frac32\Omega_{DE}
+\frac32\Omega_\sigma
  \label{eqn53}
\end{eqnarray}

The shear contribution tends to increase the deceleration parameter, whereas the cosmological-constant contribution favours accelerated expansion. Although eq.~\ref{eqn53} has the same instantaneous form as in the corresponding standard anisotropic case, the evolution of both density fractions is modified by their respective shear-response functions. Consequently, the expansion history reflects the coupled anisotropic dynamics of matter and dark energy.

\subsection{Autonomous Dynamical System for the Density Parameters}
\label{autonomous}

For studying how directional expansion changes over time, it is useful to work with the logarithmic scale-factor variable \(N=\ln a\). Here a prime represents a derivative taken with respect to \(N\), giving \(X'=\dot X/H\). This formulation converts the cosmological evolution equations into an autonomous system, following the standard dynamical-systems approach used in anisotropic cosmology.

\noindent {\bf Evolution of the shear density}

From the shear evolution eq.~\ref{eqn34},

\begin{eqnarray}
\frac{\sigma_i'}{\sigma_i}
=
3(\Lambda_{\rm eff}-1)
\label{eqn54}
\end{eqnarray}

Using \(\Omega_\sigma=\sigma^2/(3H^2)\), its logarithmic derivative is

\begin{eqnarray}
\frac{\Omega_\sigma'}{\Omega_\sigma}
=
2\frac{\sigma'}{\sigma}
-2\frac{H'}{H}
\label{eqn55}
\end{eqnarray}

Since \(H'/H=-(1+q)\), the shear-density evolution becomes

\begin{eqnarray}
\Omega_\sigma'
=
2\Omega_\sigma
\left[
3(\Lambda_{\rm eff}-1)+1+q
\right]
\label{eqn56}
\end{eqnarray}

Equivalently,

\begin{eqnarray}
\Omega_\sigma'
=
2\Omega_\sigma
\left[
q-2+3\Lambda_{\rm eff}
\right]
\label{eqn57}
\end{eqnarray}

\noindent {\bf Evolution of the matter density fraction}

The matter density parameter is defined as \(\Omega_m=\rho_m/(3H^2)\). Differentiating it with respect to \(N\) and employing the matter conservation eq.~\ref{eqn40}, we obtain:

\begin{eqnarray}
\Omega_m'
=
\Omega_m
\left[
-3(1+w_m)
-6\Lambda_m\Omega_\sigma
+2(1+q)
\right]
\label{eqn58}
\end{eqnarray}

\noindent {\bf Evolution of the dark-energy density fraction}

In the same manner, applying the dark-energy conservation eq.\ref{eqn43} to \(\Omega_{DE}=\rho_{DE}/(3H^2)\) gives

\begin{eqnarray}
\Omega_{DE}'
=
\Omega_{DE}
\left[
-3(1+w_{DE})
-6\Lambda_{DE}\Omega_\sigma
+2(1+q)
\right]
\label{eqn59}
\end{eqnarray}

The three eqs.~\ref{eqn57}--~\ref{eqn59}, together with the constraint:
\begin{eqnarray}
  \Omega_m+\Omega_{DE}+\Omega_\sigma=1,
  \label{eqn59a}
\end{eqnarray}

describe the coupled evolution of shear, matter and dark energy. Their dynamics are governed by the effective shear response \(\Lambda_{\rm eff}\) and the individual response functions \(\Lambda_m\) and \(\Lambda_{DE}\). This system provides the basis for examining the fixed points and stability of the proposed anisotropic cosmological model.

\section{Reduced Two-Dimensional Dynamical System}
\label{reduced}

To simplify the analysis, we consider matter and cosmological-constant-like dark energy, corresponding to \(w_m=0\) and \(w_{DE}=-1\). The deceleration parameter then takes the form:

\begin{eqnarray}
q=
\frac12-\frac32\Omega_{DE}
+\frac32\Omega_\sigma
\label{eqn60}
\end{eqnarray}

Using the Friedmann constraint,

\begin{eqnarray}
  \Omega_m=1-\Omega_{DE}-\Omega_\sigma,
\label{eqn61}  
\end{eqnarray}

we introduce two dimensionless variables,

\begin{eqnarray}
X=\Omega_{DE},\qquad Y=\Omega_\sigma,
\label{eqn62}
\end{eqnarray}

so that \(\Omega_m=1-X-Y\). This reduction allows the coupled background evolution to be studied in a two-dimensional phase space, following the standard approach to cosmological dynamical systems.

\noindent {\bf Reduced matter equation}

For matter, eq.~\ref{eqn58} becomes

\begin{eqnarray}
\Omega_m'
=
\Omega_m[-3-6\Lambda_mY+2(1+q)]
\label{eqn63}
\end{eqnarray}

Since \(2(1+q)=3-3X+3Y\), we obtain

\begin{eqnarray}
\Omega_m'
=
3\Omega_m
\left[
-X+Y-2\Lambda_mY
\right]
\label{eqn64}
\end{eqnarray}

\noindent {\bf Reduced dark-energy equation}

For \(w_{DE}=-1\), eq.~\ref{eqn59} gives

\begin{eqnarray}
X'
=
X[-6\Lambda_{DE}Y+2(1+q)]
\label{eqn65}
\end{eqnarray}

Therefore,

\begin{eqnarray}
X'
=
3X[-X+Y-2\Lambda_{DE}Y]
\label{eqn66}
\end{eqnarray}

Equivalently,

\begin{eqnarray}
X'
=
3X[-X+Y(1-2\Lambda_{DE})]
\label{eqn67}
\end{eqnarray}

\noindent {\bf Reduced shear equation}

Substituting the reduced deceleration parameter into eq.~\ref{eqn57}, we find

\begin{eqnarray}
Y'
=
3Y[-1-X+Y+2\Lambda_{\rm eff}]
\label{eqn68}
\end{eqnarray}

The effective response function is

\begin{eqnarray}
\Lambda_{\rm eff}
=
\Lambda_m(1-X-Y)+\Lambda_{DE}X
\label{eqn69}
\end{eqnarray}

Consequently, the shear equation becomes

\begin{eqnarray}
Y'
=
3Y\left[
-1-X+Y
+2\Lambda_m(1-X-Y)
+2\Lambda_{DE}X
\right]
\label{eqn70}
\end{eqnarray}

The reduced equations describe the coupled evolution of dark energy and shear, while the matter fraction follows from the constraint. The resulting two-dimensional system provides a convenient framework for investigating equilibrium points, their stability and the possible late-time behaviour of the anisotropic Universe.

\subsection{Nonlinear Density-Dependent Shear Feedback Functions}
\label{nonlinear}

To obtain a closed dynamical description, we introduce linear density-dependent forms for the matter and dark-energy shear-response functions. These phenomenological relations allow the anisotropic response of each component to depend on both the dark-energy fraction and the shear density. Such a formulation provides a framework for studying nonlinear cosmological dynamics \cite{citation21}.

We choose the matter response function as:

\begin{eqnarray}
\Lambda_m=\alpha_0+\alpha_1X+\alpha_2Y
\label{eqn71}
\end{eqnarray}

Similarly, the dark-energy response function is defined by

\begin{eqnarray}
\Lambda_{DE}=\beta_0+\beta_1X+\beta_2Y
\label{eqn72}
\end{eqnarray}

Here, \(\alpha_i\) and \(\beta_i\) are phenomenological coupling parameters that determine the strength of the respective shear responses. Substitution into the reduced dark-energy equation yields

\begin{eqnarray}
X'
=
3X\left[
-X+Y
-2Y(\beta_0+\beta_1X+\beta_2Y)
\right]
\label{eqn73}
\end{eqnarray}

The corresponding shear-density equation becomes:

\begin{eqnarray}
\begin{split}
Y' = 3Y\Big[ -1-X+Y
&+2(1-X-Y)(\alpha_0+\alpha_1X\\
&+\alpha_2Y)
+2X(\beta_0+\beta_1X\\
&+\beta_2Y)\Big]
\end{split}
\label{eqn74}
\end{eqnarray}

Eqs.~\ref{eqn73}--~\ref{eqn74} constitute a closed nonlinear autonomous system in the variables \(X\) and \(Y\). The cross-dependence of the response functions introduces feedback between matter, dark energy and cosmic shear. This system can therefore be used to investigate equilibrium configurations, stability conditions and the possible asymptotic evolution of the Universe.

\subsection{Fixed-Point Analysis and Accelerated Anisotropic Solutions}
\label{fixed}

The late-time behaviour of the proposed cosmological model can be investigated by identifying the equilibrium points of the autonomous system. These points correspond to configurations in which the dark-energy and shear density fractions remain constant. Their existence and stability provide information about possible cosmological evolutionary paths.

The autonomous equations are:
\begin{eqnarray}
  X'=F(X,Y),
  \label{eqn75}
\end{eqnarray}

\begin{eqnarray}
  Y'=G(X,Y)
 \label{eqn76}
\end{eqnarray}

The equilibrium conditions are:

\begin{eqnarray}
  F(X_*,Y_*)=0,
  \label{eqn77} 
\end{eqnarray}

\begin{eqnarray}
  G(X_*,Y_*)=0
   \label{eqn78}
\end{eqnarray}

Three physically relevant classes of fixed points can be identified.

\noindent {\bf Matter-dominated fixed point}

The matter-dominated solution is

\begin{eqnarray}
P_m=(0,0)
 \label{eqn79}
\end{eqnarray}

At this point, \(\Omega_m=1\).

\noindent {\bf Isotropic dark-energy fixed point}

The isotropic dark-energy solution is

\begin{eqnarray}
P_{DE}=(1,0)
 \label{eqn80}
\end{eqnarray}

It corresponds to \(\Omega_{DE}=1\) and \(\Omega_\sigma=0\).

\noindent {\bf Mixed anisotropic fixed point}

A mixed solution with nonzero dark-energy and shear fractions is represented by:

\begin{eqnarray}
P_A=(X_*,Y_*),\qquad
0<X_*<1,\quad 0<Y_*<1-X_*
 \label{eqn81}
\end{eqnarray}

This solution represents a Universe containing matter, dark energy and persistent cosmic shear.

\noindent {\bf Conditions for the anisotropic fixed point:}
For \(Y_*\neq0\), the shear eq.~\ref{eqn70} requires:

\begin{eqnarray}
-1-X_*+Y_*
+2\Lambda_m^*(1-X_*-Y_*)
+2\Lambda_{DE}^*X_*=0
 \label{eqn82}
\end{eqnarray}

Similarly, requiring \(X_*\neq0\) in eq.~\ref{eqn67} gives:

\begin{eqnarray} 
-X_*+Y_*(1-2\Lambda_{DE}^*)=0
 \label{eqn83}
\end{eqnarray}

Consequently,
\begin{eqnarray}
X_*=Y_*(1-2\Lambda_{DE}^*).
 \label{eqn84}
\end{eqnarray}

This condition relates the equilibrium dark-energy fraction directly to the shear fraction and the dark-energy feedback strength.

\noindent {\bf Constant-feedback submodel}

For analytical simplicity, we first consider constant shear-response functions:
\begin{eqnarray}
\Lambda_m=\alpha,\qquad
\Lambda_{DE}=\beta
 \label{eqn85}
\end{eqnarray}

The reduced autonomous equations then become

\begin{eqnarray} 
X'=3X[1-X+Y(1-2\beta)]
 \label{eqn86}
\end{eqnarray}

\begin{eqnarray}
Y'=3Y[
-1-X+Y+2\alpha(1-X-Y)+2\beta X
].
 \label{eqn87}
\end{eqnarray}

Here, \(\alpha\) and \(\beta\) represent the constant matter and dark-energy shear-feedback parameters, respectively. This simplified system provides a useful starting point for analytical fixed-point and stability investigations.

\noindent {\bf Analytical mixed anisotropic solution}
For \(X_*\neq0\) and \(Y_*\neq0\), eq.~\ref{eqn86} gives:

\begin{eqnarray}
  X_*=Y_*(1-2\beta)
   \label{eqn88}
\end{eqnarray}

Therefore,

\begin{eqnarray}
Y_*=\frac{X_*}{1-2\beta} 
 \label{eqn89}
\end{eqnarray}

Substituting this relation into eq.~\ref{eqn87}, the mixed fixed point, for non-degenerate parameter values, is:

\begin{eqnarray}
Y_*=
\frac{1-2\alpha}
{4(\beta-\alpha)(1-\beta)},
\qquad
X_*=
\frac{(1-2\beta)(1-2\alpha)}
{4(\beta-\alpha)(1-\beta)}
 \label{eqn90}
\end{eqnarray}

The physical viability of this solution requires

\begin{eqnarray}
  0<X_*<1,
   \label{eqn92}
\end{eqnarray}

\begin{eqnarray}
  0<Y_*<1-X_*
 \label{eqn93} 
\end{eqnarray}

These inequalities restrict the allowed values of the feedback parameters \(\alpha\) and \(\beta\).

\noindent {\bf Accelerated anisotropic expansion}

The expansion behaviour of the model can be characterized through deceleration parameter. A negative value of \(q\) refers to the accelerated expansion, while a positive value corresponds to the deceleration. Using the reduced dynamical variables, we have

\begin{eqnarray}
q=
\frac{1}{2}-\frac{3}{2}X+\frac{3}{2}Y
\label{eqn94}
\end{eqnarray}

The condition \(q<0\) therefore gives

\begin{eqnarray}
X-Y>\frac{1}{3}
\label{eqn95}
\end{eqnarray}

At the mixed anisotropic equilibrium, this condition becomes

\begin{eqnarray}
  X_*-Y_*>\frac{1}{3}
  \label{eqn96}
\end{eqnarray}

Furthermore, a non-vanishing shear contribution requires

\begin{eqnarray}
  \Omega_{\sigma*} >0
\label{eqn97}
\end{eqnarray}

Thus, when these conditions are simultaneously satisfied, the model permits an accelerated cosmological solution with persistent anisotropy and a nonzero dark-energy component. Such a possibility can be examined within the dynamical-systems framework of anisotropic cosmology. Thus the resulting cosmological model leads to an accelerated, anisotropic and dark-energy dominated Universe. 

The phase-space analysis provides a systematic method for examining the evolution of dark energy and anisotropic shear in proposed DSFAC cosmological framework. In particular, the relationship between the dark-energy density parameter and shear density parameter offers insight into the possible isotropization of the Universe and emergence of late-time cosmological attractors. However, the existence of a convergent phase-space trajectory alone does not establish stability; a complete investigation requires the determination of equilibrium points and the eigenvalues of the corresponding Jacobian matrix.

As an initial step, we consider the non-interacting DSFAC model to isolate the individual contributions of the matter and dark-energy anisotropic responses. The direct interaction parameter is therefore set to zero, \(\xi=0\), and can be introduced in a subsequent extension.

\noindent {\bf Cosmological Variables and Model Assumptions}

We consider an axisymmetric Bianchi-I Universe characterized by two independent scale factors, \(a_\perp\) and \(a_\parallel\). The normalized dark-energy density, shear density and matter density parameters are defined as

\begin{eqnarray}
X&=&\frac{\rho_{DE}}{3H^2},\\
Y&=&\frac{\sigma^2}{3H^2},\\
\Omega_m&=&1-X-Y
\label{eqn98}
\end{eqnarray}

Here, \(X\) represents the fractional contribution of dark energy, whereas \(Y\) measures the relative importance of the background shear. The matter density parameter follows directly from the normalized Friedmann constraint.

For the present investigation, we assume matter and dark energy with a constant equation-of-state parameter:

\begin{eqnarray}
w_m&=&0,\\
w_{DE}&=&w
\label{eqn99}
\end{eqnarray}

The anisotropic response coefficients are taken to be constant and are parametrized as

\begin{eqnarray}
\Lambda_m&=&\alpha,\\
\Lambda_{DE}&=&\beta,\\
\xi&=&0
\label{eqn100}
\end{eqnarray}

The parameters \(\alpha\) and \(\beta\) characterize the respective strengths of the shear-dependent responses of matter and dark energy. This separation allows their individual effects on the cosmological evolution to be investigated without the additional contribution of direct energy exchange.

\noindent {\bf Deceleration parameter and effective anisotropic feedback}

The deceleration parameter can be expressed in terms of normalized cosmological variables as:

\begin{eqnarray}
q&=&-1+\frac{3}{2}(1-X-Y)
+\frac{3}{2}(1+w)X+3Y
\label{eqn101}
\end{eqnarray}

After collecting the terms, we obtain

\begin{eqnarray}
q&=&\frac{1}{2}+\frac{3}{2}wX
+\frac{3}{2}Y
\label{eqn102}
\end{eqnarray}

To represent the combined anisotropic response of the two cosmic components, we introduce an effective feedback parameter:

\begin{eqnarray}
L&=&\alpha(1-X-Y)+\beta X
\label{eqn103}
\end{eqnarray}

This quantity combines the matter and dark-energy contributions according to their respective normalized energy densities. Consequently, the influence of anisotropic stress on the cosmological evolution depends on both the response coefficients and the relative abundance of the two components.

\noindent {\bf Autonomous dynamical system}

Using the normalized conservation equations and the shear evolution equation, the non-interacting DSFAC model can be represented by the following autonomous system:

\begin{eqnarray}
X'&=&X[-3(1+w)-6\beta Y+2(1+q)],\nonumber\\
Y'&=&2Y[q-2+3L]
\label{eqn104}
\end{eqnarray}

Here, the prime denotes differentiation w.r.t. the e-folding variable \(N=\ln a\). Substituting eqs.~\ref{eqn102} into eqs.~\ref{eqn104}, we obtain the explicit evolution equations.

The dark-energy evolution equation becomes:

\begin{eqnarray}
X'&=&X[-3w+3wX+3Y-6\beta Y]
\label{eqn104}
\end{eqnarray}

Similarly, the shear evolution equation takes the form

\begin{eqnarray}
Y'&=&2Y\left[-\frac{3}{2}
+\frac{3}{2}wX+\frac{3}{2}Y\right.\nonumber\\
&&\left.+3\alpha(1-X-Y)+3\beta X\right]
\label{eqn105}
\end{eqnarray}

Eqs.~\ref{eqn104} and ~\ref{eqn105} constitute the two-dimensional autonomous system used for the subsequent numerical investigation of the DSFAC model.

\noindent {\bf Physical Phase Space and Stability Investigation}

The normalized variables are restricted by the Friedmann constraint. For non-negative matter, dark-energy and shear densities, the physical phase space is:

\begin{eqnarray}
X&\geq&0,\qquad Y\geq0,\\
X+Y&\leq&1
\label{eqn106}
\end{eqnarray}

The principal objective is to examine the trajectories in the \(X-Y\) plane, particularly the evolution of the dark-energy fraction relative to the shear contribution. The corresponding phase-space representation is

\begin{eqnarray}
 \Omega_{DE}=X,\qquad
 \Omega_\sigma=Y
 \label{eqn107}
\end{eqnarray}

For \(X\rightarrow 1,\;Y\rightarrow 0\), dark-energy dominates with vanishing normalized shear. For \(Y\rightarrow 0\), it approach towards an isotropic cosmological configuration. But for \(X\rightarrow 0\), a negligible dark-energy contribution dominates and for \(Y>0\), a persistent anisotropic contribution to the expansion dominates. A trajectory approaching a particular point in this plane may indicate asymptotic convergence, but it does not independently establish that the point is a stable attractor. For this purpose, the equilibrium conditions:

\begin{eqnarray}
X'&=&0,\\
Y'&=&0
\label{eqn108}
\end{eqnarray}

must be solved to determine the critical points. Their stability can subsequently be investigated by evaluating the eigenvalues of the Jacobian matrix of autonomous system. This procedure follows the established dynamical-systems treatment of spatially homogeneous cosmologies \cite{citation28}.

The critical-point analysis is essential for understanding the long-term behaviour of the proposed DSFAC cosmological model. It identifies the cosmological configurations in which the normalized dark-energy and shear parameters remain constant during expansion. Such configurations provide information about possible matter-dominated, dark-energy-dominated and anisotropic cosmological regimes.

We consider the non-interacting model, with constant anisotropic-response parameters \(\alpha\) and \(\beta\), and use the autonomous system defined in this section. The equilibrium solutions are obtained by setting the derivatives of the normalized variables equal to zero. Their physical admissibility is subsequently examined using the Friedmann constraint, while their local stability is determined through linear perturbation theory and the eigenvalues of the Jacobian matrix. This procedure follows the standard dynamical-systems methodology used in cosmological investigations.

\noindent {\bf Conditions For the Existence of Critical Points}

The autonomous system is expressed in the factorized form:

\begin{eqnarray}
X'&=&XF(X,Y),\\
Y'&=&2YG(X,Y),
\label{eqn109}
\end{eqnarray}

where

\begin{eqnarray}
F(X,Y)&=&-3w+3wX+3(1-2\beta)Y,
\label{eqn110a}\\
G(X,Y)&=&-\frac{3}{2}+3\alpha
+\left(\frac{3}{2}w-3\alpha+3\beta\right)X
\nonumber\\
&&+\left(\frac{3}{2}-3\alpha\right)Y
\label{eqn110b}
\end{eqnarray}

A critical point \((X_*,Y_*)\) corresponds to a stationary solution of the normalized dynamical system and therefore satisfies eqs.~\ref{eqn108}.

The factorized structure of the equations allows the equilibrium solutions to be classified according to whether the dark-energy and shear variables vanish or remain nonzero.

\noindent {\bf Classification of the Critical Points}

\noindent {\it Point A: Matter-dominated solution}

Taking both normalized dark-energy and shear contributions to vanish gives:

\begin{eqnarray}
X_*&=&0,\qquad Y_*=0
\label{eqn112}
\end{eqnarray}

Thus, the matter-dominated critical point is

\begin{eqnarray}
  P_{m}&=&(0,0)
  \label{eqn113}
\end{eqnarray}

Using the Friedmann constraint, we obtain \(\Omega_m=1\). The corresponding deceleration parameter is

\begin{eqnarray}
  q_m&=&\frac{1}{2}
  \label{eqn114}
\end{eqnarray}

This solution represents a matter-dominated, isotropic cosmological configuration with decelerated expansion.

\noindent {\it Point B: Dark-energy-dominated isotropic solution}

For an isotropic configuration, we set \(Y_*=0\). The condition \(F(X_*,0)=0\) then gives

\begin{eqnarray}
  -3w+3wX_*&=&0
  \label{eqn115}
\end{eqnarray}

For \(w\neq0\), the resulting solution is:

\begin{eqnarray}
  P_{DE}&=&(1,0)
  \label{eqn116}
\end{eqnarray}

At this point, the matter contribution vanishes and the dark-energy density parameter becomes unity. The deceleration parameter is

\begin{eqnarray}
  q_{DE}&=&\frac{1+3w}{2}
  \label{eqn117}
\end{eqnarray}

In particular, for \(w=-1\), the solution corresponds to \(q_{DE}=-1\), representing de Sitter expansion. This point describes an isotropic dark-energy-dominated state.

\noindent {\it Point C: Shear-dominated solution}

The shear-dominated configuration is obtained by imposing \(X_*=0\) and requiring the normalized shear contribution to reach its maximum value:

\begin{eqnarray}
  X_*&=&0,\qquad Y_*=1
  \label{eqn118}
\end{eqnarray}

Consequently,

\begin{eqnarray}
  P_\sigma&=&(0,1)
  \label{eqn119}
\end{eqnarray}

At this boundary point, both the matter and dark-energy density parameters vanish, while the normalized shear parameter reaches unity. Its deceleration parameter is:

\begin{eqnarray}
  q_\sigma&=&2
  \label{eqn120}
\end{eqnarray}

This solution represents a shear-dominated cosmological regime. Its stability depends on the anisotropic-response parameters and the equation-of-state parameter of dark energy.

\noindent {\it Point D: Mixed anisotropic scaling solution}

A mixed anisotropic solution requires non-zero dark-energy and shear contributions, i.e., \(X_*\neq0\) and \(Y_*\neq0\). Accordingly, both functions in eqs.~\ref{eqn110a} and ~\ref{eqn110b} must vanish:

\begin{eqnarray}
F(X_*,Y_*)&=&0,\\
G(X_*,Y_*)&=&0
\label{eqn121}
\end{eqnarray}

For convenience, we define

\begin{eqnarray}
C&=&\frac{3}{2}w-3\alpha+3\beta,\\
D&=&\frac{3}{2}-3\alpha
\label{eqn122}
\end{eqnarray}

The two equilibrium conditions can then be written as:

\begin{eqnarray}
wX_*+(1-2\beta)Y_*&=&w,
\label{eqn123a}\\
CX_*+DY_*&=&D
\label{eqn123b}
\end{eqnarray}

Solving this system algebraically, its determinant is:

\begin{eqnarray}
\Delta&=&wD-(1-2\beta)C.
\label{eqn124}
\end{eqnarray}

For \(\Delta\neq0\), the mixed critical-point coordinates are:

\begin{eqnarray}
X_*&=&\frac{D[w-(1-2\beta)]}{\Delta},
\label{eqn125}\\
Y_*&=&\frac{w(D-C)}{\Delta}
\label{eqn126}
\end{eqnarray}

The resulting solution represents a candidate anisotropic scaling state in which the normalized dark-energy and shear contributions remain constant.

For physical consistency, the critical-point coordinates must satisfy:

\begin{eqnarray}
X_*&\geq&0,\\
Y_*&\geq&0,\\
X_*+Y_*&\leq&1
\label{eqn127}
\end{eqnarray}

These inequalities ensure that the matter density is nonnegative and that the solution lies within physically admissible phase space.

When \(\Delta=0\), the above expressions are not applicable. The corresponding algebraic equations must be examined separately to determine whether they admit no solution or a continuous family of equilibrium states.

\noindent {\bf Linear Stability Analysis Using the Jacobian Matrix}

The existence of a critical point does not necessarily imply that the corresponding cosmological solution is dynamically stable. To investigate its behaviour under small perturbations, we perform a linear stability analysis around each equilibrium configuration.

Let the dynamical variables be represented by:

\begin{eqnarray}
\mathbf{u}&=&
\begin{pmatrix}
X\\Y
\end{pmatrix},
\qquad
\mathbf{u}'=
\begin{pmatrix}
f(X,Y)\\
g(X,Y)
\label{eqn128}
\end{pmatrix}
\end{eqnarray}

Small deviations from a critical point are introduced as

\begin{eqnarray}
X&=&X_*+\delta X,\\
Y&=&Y_*+\delta Y
\label{eqn129}
\end{eqnarray}

Retaining only first-order perturbations, the linearized system becomes

\begin{eqnarray}
\begin{pmatrix}
\delta X\\
\delta Y
\end{pmatrix}'
&=&
J_*
\begin{pmatrix}
\delta X\\
\delta Y
\end{pmatrix}
\label{eqn130}
\end{eqnarray}

Here, \(J_*\) denotes the Jacobian matrix evaluated at the corresponding equilibrium point:

\begin{eqnarray}
J_*&=&
\left.
\begin{pmatrix}
\displaystyle\frac{\partial f}{\partial X}
&
\displaystyle\frac{\partial f}{\partial Y}\\[6pt]
\displaystyle\frac{\partial g}{\partial X}
&
\displaystyle\frac{\partial g}{\partial Y}
\end{pmatrix}
\right|_{(X_*,Y_*)}
\label{eqn131}
\end{eqnarray}

For the DSFAC autonomous system, the Jacobian takes the form

\begin{eqnarray}
J&=&
\begin{pmatrix}
F+3wX & 3(1-2\beta)X\\
2YC & 2G+2YD
\end{pmatrix}
\label{eqn132}
\end{eqnarray}

The eigenvalues are obtained from the characteristic equation

\begin{eqnarray}
\det(J_*-\lambda I)&=&0
\label{eqn133}
\end{eqnarray}

For a two-dimensional system, the eigenvalues can equivalently be expressed as

\begin{eqnarray}
\lambda_{\pm}
&=&\frac{1}{2}\left[
\operatorname{Tr}(J_*)\right.\nonumber\\
&&\left.\pm\sqrt{
\operatorname{Tr}(J_*)^2
-4\det(J_*)}
\right]
\label{eqn134}
\end{eqnarray}

The stability classification has been determined by the real parts of these eigenvalues. For stable attractor, both eigenvalues have negative real parts. For unstable point, at least one eigenvalue has a positive real part and neither is marginal. For a saddle point, one eigenvalue is positive and the other is negative. And for non-hyperbolic point, at least one eigenvalue has zero real part. Higher-order or nonlinear analysis is then required. This classification allows us to distinguish between cosmological solutions that attract nearby trajectories and those that repel them \cite{citation28a}.

\noindent {\bf Distinguishing Isotropic and Anisotropic Attractors}

An important objective of the DSFAC framework is to investigate whether the anisotropic response parameters can support a stable cosmological state with nonzero shear or instead drive the Universe towards isotropic expansion.

For this purpose, the equilibrium solutions are divided into two categories:

1. Isotropic attractors: These satisfy \(Y_*=0\), indicating that the normalized shear contribution vanishes at late times.

2. Anisotropic attractors: These satisfy \(Y_*>0\), indicating the persistence of a nonzero normalized shear contribution.

The corresponding phase-space trajectories in the \(X-Y\) plane can then be interpreted together with the eigenvalue analysis. In particular, a physically admissible mixed equilibrium with negative real parts of both eigenvalues would represent a stable anisotropic scaling solution.

The distinction is important because a trajectory approaching a point in a numerical phase-space diagram does not, by itself, demonstrate that the point is a stable cosmological attractor. The analytical eigenvalue calculation provides the necessary local stability criterion.

\begin{figure*}[htp]
  \centering
  \includegraphics[width=0.60\textwidth,height=0.60\textwidth]{{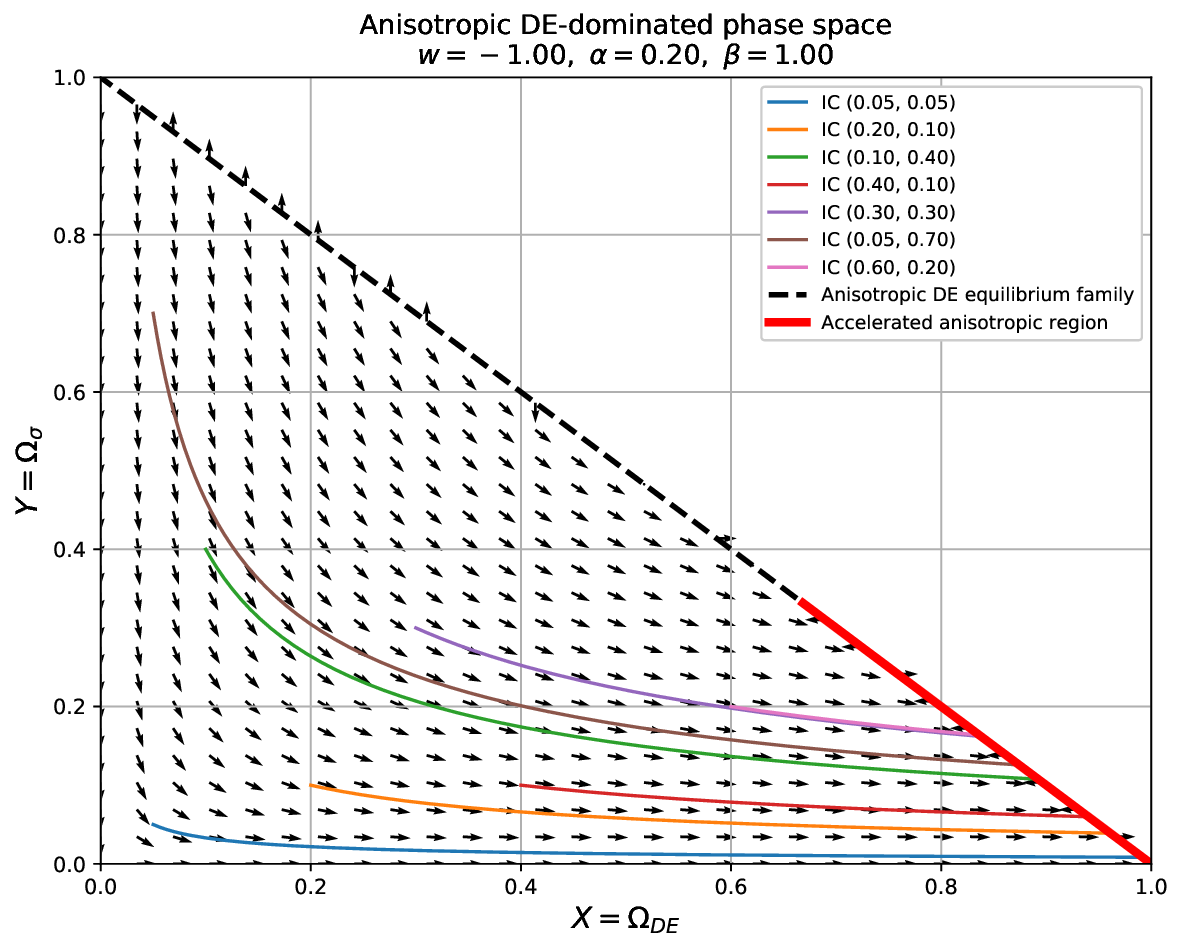}}
\caption{Phase-space portrait of the DSFAC model in the (\(\Omega_{DE},\Omega_{\sigma}\)) plane for (w=-1.0), ($\alpha=0.20$), and ($\beta=1.0$). The coloured curves represent evolutionary trajectories for different initial conditions, and the arrows indicate direction of the dynamical flow. The dashed black line, \(\Omega_{DE}+\Omega_{\sigma}=1\), corresponds to the continuous family of anisotropic dark-energy-dominated equilibrium states with \(\Omega_{m}=0\). The red segment denotes the accelerated-expansion region, satisfying \(0<\Omega_{\sigma}<1/3\) and ($q<0$).}
\label{fig:dsfac1}
\end{figure*}

The phase-space trajectories illustrated in figure~\ref{fig:dsfac1} shows the evolution of dark-energy density parameter \(\Omega_{DE}\) and the normalized shear parameter \(\Omega_\sigma\) for the DSFAC model with \(w=-1.0\), \(\alpha=0.20\), and \(\beta=1.0\). The arrows indicate the direction of evolution in \((\Omega_{DE},\Omega_\sigma)\) plane, while the coloured curves represent trajectories obtained from different initial conditions within the physical phase space. The dashed black line, defined by \(\Omega_{DE}+\Omega_\sigma=1\), represents the continuous family of anisotropic dark-energy-dominated equilibrium states for which \(\Omega_m=0\). The red portion of this boundary identifies the accelerated-expansion regime, corresponding to \(0<\Omega_\sigma<1/3\), where the deceleration parameter satisfies \(q<0\). The phase portrait therefore demonstrates that the selected feedback parameters permit an anisotropic dark-energy-dominated equilibrium family with accelerated expansion. Furthermore, the stability analysis indicates that this accelerated segment is stable against transverse perturbations, although the zero eigenvalue implies a neutral direction along the equilibrium family. Thus, the figure illustrates the existence of an accelerated anisotropic equilibrium regime rather than convergence to a unique anisotropic attractor.

\begin{figure*}[htp]
  \centering
  \includegraphics[width=0.60\textwidth,height=0.50\textwidth]{{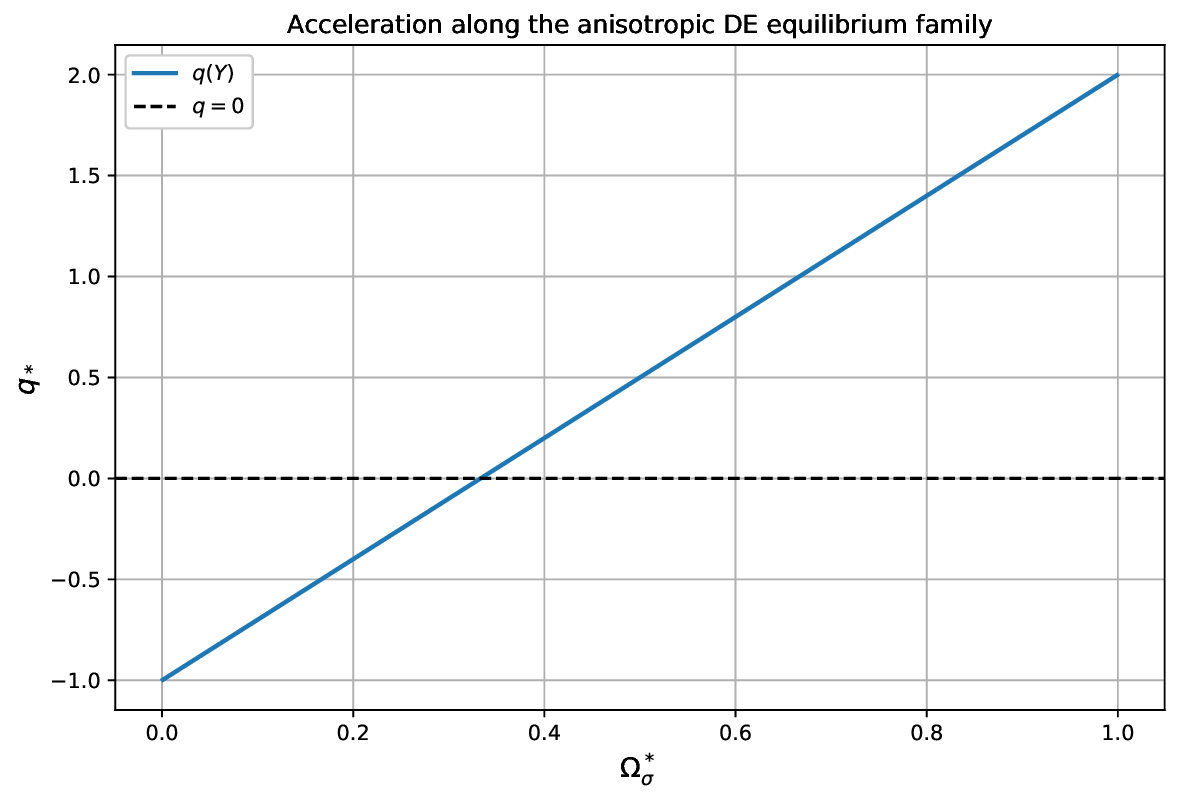}}
\caption{Variation of the deceleration parameter ($q^{*}$) with the normalized shear density parameter \(\Omega_{\sigma}^*\) along the anisotropic dark-energy-dominated equilibrium family of the DSFAC model for (w=-1.0). The solid curve represents \(q^*=-1+3\Omega_{\sigma}^*\), while the dashed horizontal line indicates the transition condition ($q^{*}=0$). Accelerated expansion occurs for \(0<\Omega_{\sigma}^*<1/3\).}
\label{fig:dsfac2}
\end{figure*}

Figure~\ref{fig:dsfac2} illustrates the variation of the deceleration parameter \(q^*\) with the normalized shear density parameter \(\Omega_\sigma^*\) along the anisotropic dark-energy-dominated equilibrium family of the DSFAC model. For the adopted equation-of-state parameter \(w=-1\), the deceleration parameter is given by \(q^*=-1+3\Omega_\sigma^*\), indicating a linear dependence on the shear contribution. The negative values of \(q^*\) at lower shear densities correspond to accelerated cosmic expansion. As \(\Omega_\sigma^*\) increases, the deceleration parameter also increases and reaches zero at \(\Omega_\sigma^*=1/3\), marking the transition between accelerated and decelerated expansion. For \(\Omega_\sigma^*>1/3\), the positive values of \(q^*\) indicate a decelerating expansion phase. This behaviour demonstrates that the shear contribution plays an important role in determining the expansion dynamics of the anisotropic Universe. In particular, the model permits accelerated expansion even in the presence of a non-vanishing anisotropic component, provided that the normalized shear density remains below one-third.

\begin{figure*}[htp]
  \centering
  \includegraphics[width=0.70\textwidth,height=1\textwidth]{{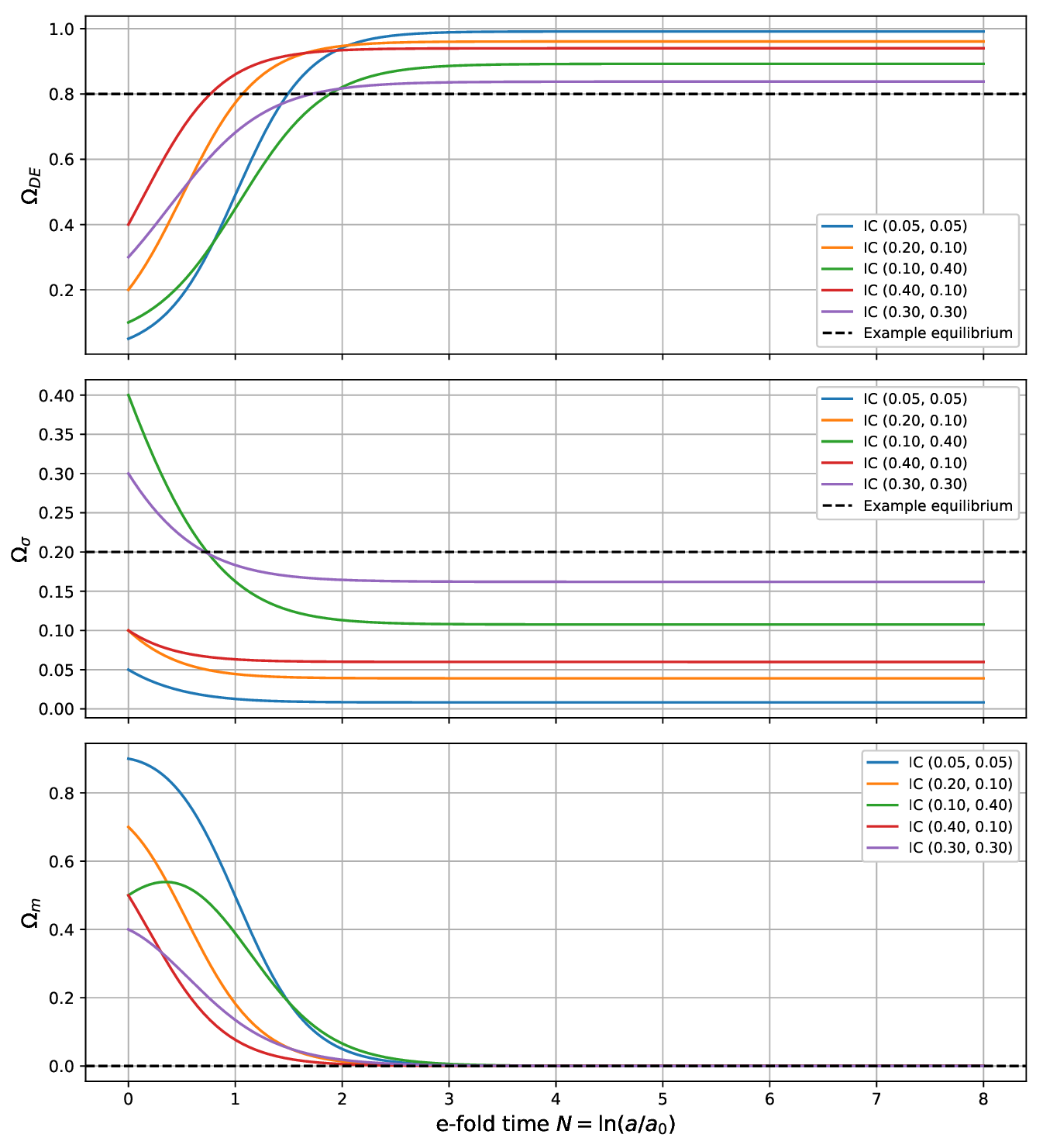}}
\caption{Evolution of the dark-energy density parameter \(\Omega_{DE}\) (upper panel), normalized shear density parameter \(\Omega_{\sigma}\) (middle panel), and matter density parameter ($\Omega_{m}$) (lower panel) w.r.t. the e-folding time ($N=\ln(a/a_{0}$)) for the DSFAC model, with (w=-1.0), ($\alpha=0.20$), and ($\beta=1.0$). Different coloured curves correspond to different initial conditions. The horizontal dashed lines represent a reference anisotropic equilibrium with ($\Omega_{DE}^*=0.80$), ($\Omega_{\sigma}^*=0.20$), and ($\Omega_{m}^*=0$) respectively. The evolution shows the suppression of the matter component and the approach towards the continuous family of anisotropic dark-energy-dominated equilibrium states.}
\label{fig:dsfac3}
\end{figure*}

Figure~\ref{fig:dsfac3} presents the evolution of the dark-energy density parameter \(\Omega_{DE}\), the normalized shear density parameter \(\Omega_\sigma\), and matter density parameter \(\Omega_m\) as functions of the e-folding time \(N=\ln(a/a_{0})\). The numerical solutions are obtained for five different initial conditions, with the model parameters fixed at \(w=-1.0\), \(\alpha=0.20\), and \(\beta=1.0\). The upper panel shows that \(\Omega_{DE}\) increases with expansion of the Universe and approaches a nearly constant value for each initial condition. In contrast, the middle panel indicates that \(\Omega_\sigma\) decreases from its initial value and settles at a small but nonzero level. The lower panel demonstrates that \(\Omega_m\) progressively decreases and approaches zero, indicating the eventual dominance of the dark-energy component. An important feature is that the final values of \(\Omega_{DE}\) and \(\Omega_\sigma\) are different for different initial conditions, while their sum approaches unity. This behaviour is consistent with the continuous family of anisotropic dark-energy-dominated equilibrium states identified analytically in the model. The horizontal dashed lines indicate one representative equilibrium, corresponding to \(\Omega_{DE}^*=0.80\), \(\Omega_\sigma^*=0.20\), and \(\Omega_m^*=0\); they are reference values rather than a common final state for all trajectories. Overall, the evolution illustrates the suppression of the matter contribution and the persistence of a nonzero shear component during the late-time evolution of the Universe.

\begin{figure*}[htp]
  \centering
  \includegraphics[width=0.60\textwidth,height=0.50\textwidth]{{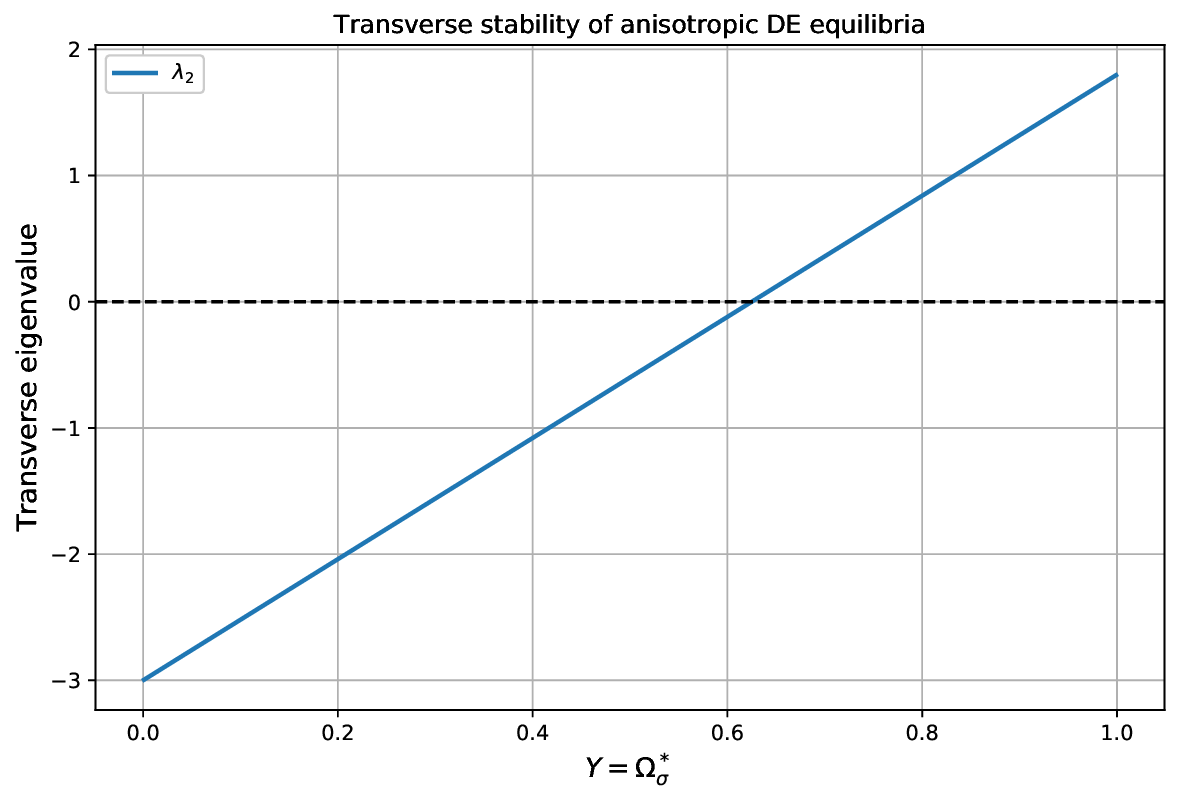}}
\caption{Variation of the transverse eigenvalue ($\lambda_{2}$) with the equilibrium shear density parameter ($\Omega_\sigma^*$) for the DSFAC model, with (w=-1.0), ($\alpha=0.20$), and ($\beta=1.0$). The solid curve represents \(\lambda_{2}=-3+4.8\Omega_\sigma^*\), while the horizontal dashed line denotes the zero-eigenvalue boundary. Negative values indicate transverse stability, whereas positive values correspond to transverse instability. The transition occurs at \(\Omega_\sigma^*=0.625\).}
\label{fig:dsfac4}
\end{figure*}

Figure~\ref{fig:dsfac4} shows the variation of transverse eigenvalue \(\lambda_2\) with the equilibrium shear density parameter \(\Omega_\sigma^*\) for the DSFAC model, with \(w=-1.0\), \(\alpha=0.20\), and \(\beta=1.0\). The eigenvalue exhibits a linear increase with the shear contribution and is expressed as \(\lambda_2=-3+4.8\Omega_\sigma^*\). At relatively small values of \(\Omega_\sigma^*\), the eigenvalue remains negative, indicating that perturbations perpendicular to the equilibrium family decay as the system evolves. The curve intersects the horizontal zero-eigenvalue line at \(\Omega_\sigma^*=0.625\), where the transverse stability changes. For \(\Omega_\sigma^*>0.625\), the eigenvalue becomes positive, indicating transverse instability. It is also important to note that the accelerated expansion regime, identified by \(0<\Omega_\sigma^*<1/3\), lies entirely within the region of negative transverse eigenvalues. Therefore, the results indicate that the accelerated portion of the anisotropic dark-energy-dominated equilibrium family is transversely stable for the adopted model parameters. Nevertheless, the other eigenvalue remains zero along the equilibrium family, implying a neutral direction and preventing the identification of these states as isolated, asymptotically stable fixed points.

\section{Energy Transfer Between Matter and Dark Energy}
\label{energy}

The energy-conservation equations in the Dual Shear-Feedback Anisotropic Cosmological (DSFAC) framework describe how the matter and dark-energy densities evolve in an anisotropically expanding Universe. Unlike the standard isotropic cosmological scenario, the presence of anisotropic pressure introduces an additional contribution to the energy evolution through its coupling with the shear of the spacetime.

We consider matter and dark energy as two distinct cosmic components, with their isotropic pressure contributions given by:

\begin{eqnarray}
p_m &=& w_m\rho_m, \\
p_{DE} &=& w_{DE}\rho_{DE}
\label{eqn135}
\end{eqnarray}

Here, \(w_m\) and \(w_{DE}\) represent the respective equations-of-state parameters. To incorporate the response of each component to the background anisotropic expansion, we introduce the following constitutive relations:

\begin{eqnarray}
\pi_i^m &=& \rho_m\Lambda_m\frac{\sigma_i}{H},\\
\pi_i^{DE} &=& \rho_{DE}\Lambda_{DE}
\frac{\sigma_i}{H}
\label{eqn136}
\end{eqnarray}

The parameters \(\Lambda_m\) and \(\Lambda_{DE}\) characterize the respective strengths of the anisotropic stress responses of matter and dark energy. The quantity \(\sigma_i\) denotes directional shear component, while \(H\) is the mean Hubble expansion rate. This phenomenological prescription provides a direct connection between the anisotropic stresses and the shear dynamics of the cosmological background.

Following the covariant energy-conservation framework for an anisotropic cosmological fluid \cite{citation29a}, the homogeneous energy equation for a separately conserved component can be expressed as:

\begin{eqnarray}
\dot{\rho}+3H(\rho+p)
+\sum_i\sigma_i\pi_i=0
\label{eqn137}
\end{eqnarray}

The last term represents the contribution arising from the interaction between the directional shear and anisotropic pressure. Substituting the DSFAC constitutive relation into this term gives:

\begin{eqnarray}
\sum_i\sigma_i\pi_i
&=&\frac{\rho\Lambda}{H}
\sum_i\sigma_i^2 \nonumber\\
&=&\frac{2\rho\Lambda\sigma^2}{H},
\label{eqn138}
\end{eqnarray}

where we have adopted the shear convention

\begin{eqnarray}
  \sum_i\sigma_i^2=2\sigma^2
  \label{eqn139}
\end{eqnarray}

Consequently, the energy evolution of the matter component is obtained as:

\begin{eqnarray}
\dot{\rho}_m+3H(1+w_m)\rho_m
+2\rho_m\Lambda_m\frac{\sigma^2}{H}=0
\label{eqn140}
\end{eqnarray}

Similarly, the corresponding conservation equation for dark energy becomes:

\begin{eqnarray}
\dot{\rho}_{DE}+3H(1+w_{DE})\rho_{DE}
+2\rho_{DE}\Lambda_{DE}\frac{\sigma^2}{H}=0
\label{eqn141}
\end{eqnarray}

These equations demonstrate that the evolution of both cosmic components depends not only on the mean expansion and their respective equations of state but also on the shear-dependent anisotropic response. In the isotropic limit, \(\sigma^{2}=0\), the additional contributions vanish, and the standard continuity equations of homogeneous cosmology are recovered \cite{citation29b}.

It is important to distinguish these shear-dependent contributions from a direct energy-transfer term \(Q\). Eqs.~\ref{eqn140} and ~\ref{eqn141} describe separately conserved matter and dark-energy components, with anisotropic stresses modifying their individual energy evolution. If an explicit interaction between the two components is introduced, \(Q\) must be incorporated separately into their conservation equations.

To investigate the possibility of energy exchange between dark energy and matter, we extend the DSFAC framework by introducing a direct interaction term \(Q\). In an interacting cosmological scenario, the two components are not independently conserved; instead, energy lost by one component is transferred to the other. Such interactions have been widely investigated in dynamical dark-energy cosmology as a possible extension of the standard cosmological model \cite{citation29}.

We adopt the convention that a positive value of \(Q\) corresponds to energy transfer from dark energy to matter, whereas a negative value represents energy flow in the opposite direction. This sign convention is consistent with interacting dark-energy formalism commonly adopted in cosmological studies \cite{citation29}. Accordingly, the modified conservation equations incorporating both the direct interaction and the shear-dependent anisotropic contributions are:

\begin{eqnarray}
\dot{\rho}_m+3H(1+w_m)\rho_m
+2\rho_m\Lambda_m\frac{\sigma^2}{H}
&=&Q, \nonumber\\[4pt]
\dot{\rho}_{DE}+3H(1+w_{DE})\rho_{DE}
+2\rho_{DE}\Lambda_{DE}\frac{\sigma^2}{H}
&=&-Q
\label{eqn142}
\end{eqnarray}

Here, \(Q\) determines the magnitude and direction of the direct energy exchange between the two cosmic sectors. The opposite signs ensure that the interaction redistributes energy between matter and dark energy without introducing an additional source or sink in the combined system.

To establish the conservation of the total energy density, we add the two equations in ~\ref{eqn142}. Since the interaction terms have equal magnitudes and opposite signs, they cancel exactly:

\begin{eqnarray}
  Q-Q=0
  \label{eqn143}
\end{eqnarray}

The resulting equation for the combined matter-dark-energy system is therefore:

\begin{eqnarray}
\dot{\rho}_m+\dot{\rho}_{DE}
&+&3H\left[(1+w_m)\rho_m
+(1+w_{DE})\rho_{DE}\right]\nonumber\\
&+&2\frac{\sigma^2}{H}
\left(\rho_m\Lambda_m+
\rho_{DE}\Lambda_{DE}\right)=0
\label{eqn144}
\end{eqnarray}

Eq.~\ref{eqn144} represents the total energy-conservation condition of the interacting DSFAC cosmological system. Although the individual energy densities evolve through direct exchange, the interaction does not alter the total energy balance. The shear-dependent terms remain in the combined equation because they describe the contribution of anisotropic stresses to the energy evolution rather than direct energy transfer between the two sectors.

This distinction is important: \(Q\) governs the exchange of energy between matter and dark energy, whereas the terms proportional to \(\Lambda_m\) and \(\Lambda_{DE}\) describe their respective responses to the anisotropic expansion. The cancellation of \(Q\) thus provides an essential consistency condition for the interacting formulation \cite{citation30}.

In the limiting case \(Q=0\), eq.~\ref{eqn144} remains unchanged, while the individual equations reduce to the separately conserved relations given in eqs.~\ref{eqn140} and ~\ref{eqn141}. Hence, the interacting DSFAC model naturally contains the non-interacting formulation as a special case.

To describe the energy exchange between matter and dark energy, we introduce a phenomenological interaction function \(Q\) into the conservation equations of the DSFAC cosmological framework. The interaction is assumed to depend on the expansion rate and the energy densities of both cosmic components. We consider the following interaction prescription:

\begin{eqnarray}
Q=3H\xi\,
\frac{\rho_m\rho_{DE}}
{\rho_m+\rho_{DE}}
\label{eqn145}
\end{eqnarray}

Here, \(H\) denotes the mean Hubble expansion rate, while \(\rho_m\) and \(\rho_{DE}\) represent the matter and dark-energy densities, respectively. The dimensionless parameter \(\xi\) controls the strength and direction of energy exchange. The factor of 3 is introduced for convenience and follows the conventional normalization used in cosmological interaction models.

The selected interaction function possesses several useful properties. First, it has the correct physical dimensions. Since the Hubble parameter has dimensions of inverse time and the energy densities have dimensions of energy per unit volume, we obtain:

\begin{eqnarray}
[H]=T^{-1}
\label{eqn146a}
\end{eqnarray}

\begin{eqnarray}
[\rho_m]=[\rho_{DE}]=\text{energy density}.
\label{eqn146b}
\end{eqnarray}

\begin{eqnarray}
[Q]=\frac{\text{energy density}}{\text{time}}.
\label{eqn146c}
\end{eqnarray}

Thus, \(\xi\) is dimensionless, and the interaction term has the required dimensions for inclusion in the continuity equations.

The density-dependent factor in eq.~\ref{eqn145} is symmetric under the interchange of matter and dark energy. Moreover, it suppresses the interaction whenever either component becomes negligible, provided the denominator remains nonzero. In particular,

\begin{eqnarray}
\lim_{\rho_m\rightarrow 0}Q&=&0,\\
\lim_{\rho_{DE}\rightarrow 0}Q&=&0
\label{eqn147}
\end{eqnarray}

This property ensures that the proposed interaction does not generate a finite energy transfer when one of the two components is absent. Such a density-dependent prescription is useful for studying cosmological evolution across different matter and dark-energy domination regimes.

The direction of the energy transfer is determined by sign of the coupling parameter. For an expanding Universe (\(H>0\)) with non-negative matter and dark-energy densities, the interaction has the following interpretation:

\begin{eqnarray}
\xi=0 &\Rightarrow& Q=0,\\
\xi>0 &\Rightarrow& Q>0,\\
\xi<0 &\Rightarrow& Q<0
\end{eqnarray}

Therefore, under the sign convention adopted in eq.~\ref{eqn142}, positive \(\xi\) describes energy transfer from dark energy to matter, whereas negative \(\xi\) corresponds to energy transfer from matter to dark energy.

The proposed interaction also has an important mathematical restriction. Its denominator must remain nonzero, so the physical domain of the model requires:

\begin{eqnarray}
  \rho_m+\rho_{DE}\neq 0
  \label{eqn148}
\end{eqnarray}

For non-negative densities, this condition is satisfied whenever at least one component has a nonzero energy density.

The present density-dependent form of eq.~\ref{eqn145} provides a symmetric alternative that suppresses the interaction when either component becomes negligible \cite{citation31}--\cite{citation32}. In the DSFAC framework, this interaction prescription completes the description of the coupled matter-dark-energy sector while retaining the individual shear-dependent contributions introduced through the anisotropic stress parameters \(\Lambda_m\) and \(\Lambda_{DE}\).

To investigate the dynamical behaviour of the interacting DSFAC cosmological model, it is convenient to express the governing equations in terms of dimensionless variables. This reformulation reduces the explicit dependence on the Hubble expansion rate and provides a suitable framework for analysing the evolution of cosmological parameters, critical points and their stability. The use of normalized variables and e-folding time is a standard approach in the dynamical-systems analysis of cosmological models.

We introduce the logarithmic scale-factor variable, commonly known as the e-folding time,

\begin{eqnarray}
N&=&\ln a,\\
a&=&(a_\perp^2a_\parallel)^{1/3}
\label{eqn149}
\end{eqnarray}

Here, \(a_\perp\) and \(a_\parallel\) denote the transverse and longitudinal scale factors, respectively. Since \(dN/dt=H\), differentiation with respect to \(N\) can be expressed as

\begin{eqnarray}
  \frac{d}{dN}&=&\frac{1}{H}\frac{d}{dt}
  \label{eqn150}
\end{eqnarray}

Throughout the subsequent analysis, a prime denotes differentiation with respect to \(N\). We also introduce the deceleration parameter \(q\), which characterizes the acceleration or deceleration of cosmic expansion:

\begin{eqnarray}
\frac{\dot H}{H^2}&=&-(1+q)
\label{eqn152}
\end{eqnarray}

\noindent {\bf Normalized Interaction Function}
  
We define the dimensionless matter density, dark-energy density and shear parameter through:

\begin{eqnarray}
\rho_m&=&3H^2\Omega_m,\\
\rho_{DE}&=&3H^2X,\\
\sigma^2&=&3H^2Y
\label{eqn153}
\end{eqnarray}

The Friedmann constraint is taken to be

\begin{eqnarray}
  \Omega_m+X+Y&=&1
  \label{eqn154}
\end{eqnarray}

Using these normalized quantities in the phenomenological interaction prescription ~\ref{eqn145}, we obtain:

\begin{eqnarray}
Q&=&3H\xi
\frac{(3H^2\Omega_m)(3H^2X)}
     {3H^2(\Omega_m+X)}
     \label{eqn155}
\end{eqnarray}

After simplifying, the interaction function becomes

\begin{eqnarray}
Q&=&9H^3\xi
\frac{\Omega_m X}{\Omega_m+X}
\label{eqn156}
\end{eqnarray}

Furthermore, the Friedmann constraint implies

\begin{eqnarray}
  \Omega_m+X&=&1-Y
  \label{eqn157}
\end{eqnarray}

Consequently, the normalized interaction takes the form

\begin{eqnarray}
Q&=&9H^3\xi
\frac{\Omega_m X}{1-Y}
\label{eqn158}
\end{eqnarray}

For convenience in the numerical and analytical treatment, we introduce the dimensionless interaction measure

\begin{eqnarray}
\frac{Q}{3H^3}&=&
3\xi\frac{\Omega_m X}{1-Y}
\label{eqn159}
\end{eqnarray}

This expression explicitly connects the energy exchange to the relative contributions of matter, dark energy and anisotropic shear. The interaction becomes negligible when either matter or dark energy approaches zero, provided the denominator remains finite.
\noindent {\bf Evolution Equation For the Matter Density Parameter}

We now deduce the evolution equation for \(\Omega_m\) by incorporating the interaction function into the matter conservation equation. From eq.~\ref{eqn142}, the matter sector satisfies:

\begin{eqnarray}
\dot{\rho}_m+3H(1+w_m)\rho_m
+2\rho_m\Lambda_m\frac{\sigma^2}{H}
=Q
\label{eqn160}
\end{eqnarray}

Dividing throughout by \(H\rho_m\), we obtain

\begin{eqnarray}
\frac{\dot{\rho}_m}{H\rho_m}
&=&-3(1+w_m)
-2\Lambda_m\frac{\sigma^2}{H^2}
+\frac{Q}{H\rho_m}
\label{eqn161}
\end{eqnarray}

Using the normalized shear variable \(Y=\sigma^2/(3H^2)\), the anisotropic contribution can be written as

\begin{eqnarray}
2\Lambda_m\frac{\sigma^2}{H^2}
=6\Lambda_mY
\label{eqn162}
\end{eqnarray}

Similarly, substituting the interaction prescription ~\ref{eqn145}, together with the normalized density variables, gives

\begin{eqnarray}
\frac{Q}{H\rho_m}
&=&3\xi\frac{\rho_{DE}}
{\rho_m+\rho_{DE}}\nonumber\\
&=&3\xi\frac{X}{\Omega_m+X}\nonumber\\
&=&3\xi\frac{X}{1-Y}
\label{eqn163}
\end{eqnarray}

Combining these results, the matter-density evolution becomes

\begin{eqnarray}
\frac{\dot{\rho}_m}{H\rho_m}
&=&-3(1+w_m)-6\Lambda_mY
+3\xi\frac{X}{1-Y}
\label{eqn164}
\end{eqnarray}

To obtain the corresponding normalized evolution equation, we use the definition

\begin{eqnarray}
  \Omega_m&=&\frac{\rho_m}{3H^2}
 \label{eqn165} 
\end{eqnarray}

Taking its logarithmic derivative w.r.t. the e-folding variable \(N\), we find:

\begin{eqnarray}
\frac{\Omega_m'}{\Omega_m}
&=&\frac{\dot{\rho}_m}{H\rho_m}
-2\frac{\dot H}{H^2}
\label{eqn166}
\end{eqnarray}

Substituting eqs.~\ref{eqn152} and ~\ref{eqn164} into the above expression yields the final evolution equation:

\begin{eqnarray}
\Omega_m'
&=&\Omega_m\left[
-3(1+w_m)-6\Lambda_mY
+2(1+q)\right.\nonumber\\
&&\left.\qquad
+3\xi\frac{X}{1-Y}
\right]
\label{eqn167}
\end{eqnarray}

Eq.~\ref{eqn167} describes the evolution of the normalized matter density under the combined influence of cosmic expansion, anisotropic stress and direct energy exchange with dark energy. The term proportional to \(\Lambda_m Y\) accounts for the shear-dependent contribution, whereas the term containing \(\xi\) represents the direct interaction between two components.

In particular, the positive sign of the interaction contribution follows directly from the adopted convention that \(Q>0\) corresponds to energy transfer from dark energy to matter. In absence of direct interaction (\(\xi=0\)), the equation reduces to the non-interacting anisotropic matter evolution equation. Similarly, when the shear vanishes (\(Y=0\)), the explicit anisotropic contribution disappears.

This normalized formulation provides the starting point for constructing the complete autonomous dynamical system and investigating its equilibrium solutions and stability properties, following the standard dynamical-systems approach in cosmology.

\section{Conclusions}
\label{conclusions}

In this work, we have developed the Dual Shear-Feedback Anisotropic Cosmology (DSFAC) model within an axisymmetric Bianchi-I spacetime to investigate the influence of anisotropic stresses on the evolution of the Universe \cite{citation33}. The framework considers independent shear-dependent responses in the matter and dark-energy components, described by \(\Lambda_m\) and \(\Lambda_{DE}\), respectively. These functions determine how the anisotropic stresses of the two components contribute to the evolution of cosmic shear. Unlike models in which the anisotropic response is restricted to a single cosmic component, the present formulation accounts for the contributions of both dark energy and matter. Their combined influence is represented by \(\Lambda_{\rm eff}\), which plays an important role in determining the evolution of anisotropy. The model is formulated in the context of anisotropic cosmology \cite{citation34} and draws motivation from previous investigations of anisotropic dark energy.

An important feature of the DSFAC framework is the coupling between the anisotropic stresses and the cosmic shear. The shear evolution equation shows that the behaviour of the absolute shear amplitude depends on the value of \(\Lambda_{\rm eff}\). In an expanding Universe, the absolute shear decreases when \(\Lambda_{\rm eff}<1\), remains instantaneously constant when \(\Lambda_{\rm eff}=1\), and increases when \(\Lambda_{\rm eff}>1\). These conditions illustrate the competition between the damping associated with cosmic expansion and the contribution of anisotropic stresses. However, the evolution of the normalized shear parameter \(\Omega_\sigma\) is also influenced by the deceleration parameter \(q\). Therefore, a decrease in the absolute shear does not necessarily guarantee a decrease in the normalized shear. Both quantities are important when examining whether the cosmological evolution approaches isotropy \cite{citation35}.

The modified conservation equations demonstrate that anisotropic stresses also affect the evolution of the matter and dark-energy densities. The effective equations of state, contain contributions involving \(\Lambda_m\Omega_\sigma\) and \(\Lambda_{DE}\Omega_\sigma\), respectively. Consequently, even matter, for which \(w_m=0\), can acquire a shear-dependent contribution to its background evolution. Similarly, dark energy with \(w_{DE}=-1\) can exhibit a modified density evolution in the presence of anisotropic stress. This behaviour establishes a connection between the cosmic shear and the evolution of the individual energy components. Although the anisotropic stresses are trace-free, they influence the cosmological background through the coupled evolution of the energy densities and the shear. Such effects are relevant to the broader study of anisotropic stresses in dark-energy cosmologies \cite{citation36}--\cite{citation39}.

The inclusion of the interaction term \(Q\) provides an additional possibility for investigating energy exchange between matter and dark energy. According to the sign convention adopted in this work, \(Q>0\) corresponds to energy transfer from dark energy to matter, whereas \(Q<0\) represents energy transfer in the opposite direction. The interaction modifies the individual conservation equations while maintaining the total energy balance of two components. In the present formulation, the interaction represents energy exchange without an additional directional momentum transfer or an independent anisotropic stress. The shear evolution equation is therefore based on this assumption. The study of interacting dark-sector components has an established background in cosmology \cite{citation40}--\cite{citation41}, and the DSFAC model considers this possibility alongside the anisotropic responses of both dark energy and matter.

The stability of the equilibrium points is investigated using the Jacobian matrix and its eigenvalues. This analysis determines the behaviour of nearby cosmological trajectories and identifies whether a particular equilibrium configuration can act as an attractor, a repeller, or a saddle point. When both eigenvalues have negative real parts, the corresponding point is locally stable; positive real parts indicate instability, while eigenvalues with real parts of opposite signs identify a saddle configuration. If an eigenvalue has a vanishing real part, linear stability analysis alone is insufficient to establish the nature of the equilibrium point. For the interacting case, the stability analysis must be performed using the complete autonomous system containing \(Q\), since the interaction modifies the evolution equations and can consequently change the stability properties of the critical points. This approach follows the standard dynamical-systems treatment of homogeneous cosmological models \cite{citation42}.

The deceleration parameter \(q\) provides an important condition for distinguishing accelerating and decelerating cosmological solutions. For matter and dark energy with \(w_{DE}=-1\), accelerated expansion requires the dark-energy fraction \(X\) to exceed the normalized shear fraction \(Y\) by more than one-third. Thus, the presence of dark energy alone does not necessarily guarantee accelerated expansion; the contribution from anisotropy must also be considered. A physically meaningful accelerated solution must satisfy the equilibrium conditions, remain within the allowed phase space, and have \(q<0\). In particular, a mixed anisotropic equilibrium with non-zero shear can describe accelerated expansion if it satisfies this condition. Its interpretation as a possible late-time attractor additionally requires the corresponding stability analysis.

The constant-feedback case, in which \(\Lambda_{m}=\alpha\) and \(\Lambda_{DE}=\beta\), provides a simplified limit of the general DSFAC formulation. This case makes it possible to examine the individual contributions of matter and dark energy to the anisotropic response while retaining the essential structure of the shear-feedback mechanism. The more general formulation allows these responses to depend on the cosmological density fractions, providing a broader description of their evolution. Similarly, setting \(Q=0\) recovers the non-interacting case, in which matter and dark energy evolve according to their separate conservation equations. These limiting cases provide useful reference points for investigating the effects of anisotropic feedback and energy exchange on cosmological dynamics.

The results presented in the figures provide a consistent picture of late-time behaviour of the DSFAC cosmological model. The phase-space analysis demonstrates the existence of a continuous family of anisotropic dark-energy-dominated equilibrium states, characterised by a vanishing matter contribution and nonzero dark-energy and shear density parameters. The numerical evolution further illustrates that the matter density decreases with expansion of Universe, while the dark-energy and shear contributions approach different equilibrium values depending on the initial conditions. The variation of the deceleration parameter shows that accelerated expansion is possible for \(0<\Omega_\sigma^{*}<1/3\), indicating that a non-vanishing shear contribution is compatible with an accelerating cosmic expansion. The eigenvalue analysis establishes that this accelerated portion of the equilibrium family is stable against transverse perturbations, since the corresponding eigenvalue remains negative throughout this interval. However, the presence of a zero eigenvalue indicates a neutral direction along the equilibrium family, rather than an isolated asymptotically stable fixed point. Taken together, these results show that the DSFAC framework allows an accelerating late-time cosmological regime in which dark energy dominates.

Overall, the DSFAC model provides a framework for examining the coupled evolution of cosmic shear, matter, and dark energy in an anisotropic Universe. The independent anisotropic responses \(\Lambda_m\) and \(\Lambda_{DE}\), together with their combined contribution \(\Lambda_{\rm eff}\), determine how the two cosmic components influence the shear evolution. The interaction term \(Q\) further extends the framework by allowing energy exchange between matter and dark energy. The reduced autonomous system and the stability analysis offer a systematic way to investigate the existence, physical admissibility, and dynamical behaviour of isotropic and anisotropic equilibrium solutions. The model therefore provides a phenomenological setting in which the effects of anisotropic stresses and dark-sector interactions on cosmic expansion can be explored.

\paragraph{Acknowledgments}:
The author thank the department of physics, Chandigarh University for providing facilities and support.

\end{document}